\documentclass[11pt,draftcls,onecolumn]{IEEEtran}
\usepackage{amsmath,amssymb,amsthm}
\usepackage{enumitem}
\usepackage{hyperref}
\usepackage{amsopn}
\usepackage{color}
\usepackage{tikz}

\DeclareMathOperator{\TV}{TV}
\newtheorem{lemma}{Lemma}
\newtheorem{theorem}{Theorem}
\newtheorem{proposition}{Proposition}
\newtheorem{cor}{Corollary}
\newtheorem{remark}{Remark}
\newcommand{\p}{\mathbb{P}}
\newcommand{\e}{\mathbb{E}}
\newcommand{\calO}{\mathcal{O}}
\newcommand{\sucst}{\succeq_{\rm st}}

\title{A Multi-Letter Characterization \\ of Information Velocity} 
\author{Jonathan Scarlett\thanks{The author is with the Department of Computer Science, Department of Mathematics, and Institute of Data Science at the National University of Singapore.  e-mail: scarlett@comp.nus.edu.sg}\thanks{This work is supported by the National University of Singapore under the Presidential Young Professorship grant scheme.}}

\begin{document}
\maketitle
\begin{abstract}
We consider the problem of relaying information over a tandem of identical discrete memoryless channels, with a growing number of hops.  Specifically, we study the \emph{information velocity}, which is defined as the asymptotic ratio of the number of hops to the minimum number of time steps required to transmit a 1-bit message with a prescribed error probability.  Our main result gives a multi-letter characterization of the information velocity expressed in terms of the optimal error probabilities for 1-bit transmission over finite tandems of channels.  This characterization implies that the information velocity is independent of the choice of fixed error probability in $(0,1/2)$.  We further strengthen this by showing an exponential phase transition: The optimal error probability converges exponentially fast to zero below the information velocity, and exponentially fast to the random guessing performance above the information velocity.  Moreover, the same findings hold when the number of message bits exceeds one and may grow sublinearly in the number of hops.  Further consequences of our results include (i) continuity of the information velocity in the channel transition probabilities, and (ii) establishing that an existing converse for the binary symmetric channel, based on the strong data processing inequality, is not tight.
\end{abstract}
%\begin{IEEEkeywords}
%Information velocity, relay channels, many-hop relaying
%\end{IEEEkeywords}

\section{Introduction}

Relay channels are among the most fundamental building blocks of network information theory. While most results on relay channels concern a fixed number of hops (e.g., see \cite[Ch.~16]{el2011network}), the regime in which the number of hops grows with the transmission time raises distinct questions. One such question concerns the speed at which a single bit (or more generally, multiple bits) can be relayed over a long tandem of noisy channels \cite{Huleihel19,schulman_1994,Lin22Velocity}. The optimal speed, referred to as the \emph{information velocity}, is defined as the asymptotic ratio of the number of hops to the minimum transmission time required to attain a prescribed error probability. 

While previous works have established various upper and lower bounds on the information velocity for certain specific channels, precise characterizations have generally remained elusive, and several basic questions remain unanswered even in the case of identical discrete memoryless channels (DMCs):
\begin{itemize}
    \item Does the optimal velocity converge to a fixed limit as the number of hops grows?
    \item Does the information velocity depend on the choice of fixed target error probability?
    \item How does the error probability behave at velocities above or below the information velocity?
    \item How many bits can be transmitted at speeds approaching the information velocity?
\end{itemize}
In this paper, we address each of these questions, with our central result being a multi-letter characterization of the information velocity expressed in terms of optimal 1-bit transmission error probabilities over chains of various lengths. We further explore several consequences of this characterization, both for specific channels and for general DMCs; see Section~\ref{sec:related} for a more detailed summary of our contributions. 

We emphasize that our focus is on the information-theoretic limits of the problem. In Section~\ref{sec:computational}, we briefly discuss computational aspects, arguing that several of our results formally continue to hold under the constraint of polynomial-time encoding and decoding, but that for practical purposes, our proposed protocol should still be viewed as non-constructive and computationally inefficient.

\subsection{Problem Setup} \label{sec:setup}

We consider a chain of $m+1$ nodes indexed by $\{0,1,\dotsc,m\}$; node $0$ is the encoder, node $m$ is the decoder, and the remaining nodes are relays. Node $0$ is given a message $\Theta$ that is uniformly distributed on $\{0,1\}^k$, with the special case $k=1$ (i.e., 1-bit transmission) being of particular interest. At each time step $i\in\{1,2,\ldots,n\}$, node $j$ ($0\leq j\leq m-1$) sends a symbol $X_{i,j}$ to node $j+1$ through a discrete memoryless channel (DMC) with finite input and output alphabets $\mathcal{X}$ and $\mathcal{Y}$ and transition law $W(y|x)$; we denote the output of this transmission by $Y_{i,j}$. All of the channels have the same transition law $W$, and they are memoryless and independent across nodes. We assume that $W$ has positive channel capacity, or equivalently, that at least two of its input symbols induce distinct output distributions (otherwise, the output is independent of the input and no communication is possible).

Importantly, a given transmission $X_{i,j}$ at node $j \ge 1$ can only depend on what was previously received, i.e., $Y_{1,j-1},Y_{2,j-1},\ldots,Y_{i-1,j-1}$, while the input $X_{i,0}$ at the encoder can depend on $\Theta$. After $n$ time steps, node $m$ outputs an estimate $\hat{\Theta}$ of $\Theta$. Formally, we define the history of received symbols at node $j$ and time $i$ as
\begin{equation}
	H_j(i)=(Y_{1,j-1},\ldots,Y_{i,j-1}), \quad 1\leq j\leq m \label{eq:history}
\end{equation}
with $H_j(0) = \emptyset$ and $H_0(i)=\Theta$ for all $i\geq 0$; then, the encoding and decoding functions take the form
\begin{align}
    X_{i,j}&=f_{i,j}(H_j(i-1)),\quad 0\leq j\leq m-1, \label{eq:encoders}\\
    \hat{\Theta}&=g(H_m(n)). \label{eq:decoder}
\end{align}
A \emph{protocol} consists of a choice of the functions $\{f_{i,j}\}$ and $g$, and we place no computational restrictions on these functions.  We also emphasize that we do not permit any feedback throughout the network.

We restrict attention to deterministic protocols except where stated otherwise; this is without loss of optimality when minimizing the average error probability (see \eqref{eq:error_def} below), since any randomized protocol can be viewed as a mixture of deterministic protocols. Nevertheless, it is sometimes convenient to introduce auxiliary randomness in the achievability proofs and then fix this randomness to a specific realization without increasing the average error probability.

We define the minimum average error probability over all protocols as
\begin{equation}
	e_{m,k}(n) = \min_{\{f_{i,j}\},\, g} \p(\hat{\Theta}\ne\Theta),
	\label{eq:error_def}
\end{equation}
where the dependence on $W$ is left implicit. In the 1-bit case, we write
\begin{equation}
	e_m(n) = e_{m,1}(n).
	\label{eq:error_one_bit}
\end{equation}
We also allow $n=0$, in which case the decoder has no observations and $e_m(0)=\frac12$.  
We will sometimes also consider the maximal error probability, either as an intermediate step towards average-error results or when the stronger maximal-error guarantees can be obtained with little additional effort; it is defined as
\begin{equation}
	e^{\max}_{m,k}(n)=\min_{\{f_{i,j}\},g}\max_{\theta\in\{0,1\}^k}\p(\hat{\Theta}\neq\theta\mid\Theta=\theta).
\end{equation}

For $k=1$ and $\epsilon\in(0,\frac12)$, we let $n^*_{\epsilon}(m,W)$ denote the minimum transmission time $n$ such that $e_m(n)\leq\epsilon$. Following \cite{Lin22Velocity}, we define the {\em information velocity} as
\begin{equation}
    v(W)=\lim_{m\to\infty}\frac{m}{n^*_{1/3}(m,W)}, \label{eq:iv}
\end{equation}
provided that the limit exists. In Theorem~\ref{thm:main} below, we will show that this is indeed the case, and that the same limit is obtained when the choice $\epsilon = \frac{1}{3}$ is replaced by any fixed $\epsilon \in (0,\frac12)$. % Since at least $m$ time steps are needed for any information about $\Theta$ to reach node $m$, we have $v(W)\leq 1$. 
% When $W$ is a binary symmetric channel (BSC) with crossover probability $p$, we also use the notation $v(p)$ and $n^*(m,p)=n^*_{1/3}(m,W)$, as in \cite{Lin22Velocity}.

To distinguish $v(W)$ from a general fixed velocity (i.e., a fixed limiting value of $m/n$ that may be above or below $v(W)$), we will sometimes refer to it as the \emph{optimal velocity} or the \emph{critical velocity}.

\subsection{Related Work and Contributions} \label{sec:related}

{\bf Related work.} The above problem dates back to the work of Rajagopalan and Schulman \cite{schulman_1994} on distributed computation, whose results imply positive information velocity for the binary symmetric channel (BSC), albeit with a computationally intractable protocol. The question of more precisely characterizing the information velocity for the BSC was subsequently raised by Polyanskiy and further highlighted by Huleihel \emph{et al.}~\cite{Huleihel19}.  Ling and Scarlett \cite{Lin22Velocity} gave a simple and computationally efficient construction attaining positive information velocity, and studied its low-noise and high-noise behavior. The existence of the limit defining the information velocity was noted as being open in \cite[Footnote~2]{Lin22Velocity}.

Information velocity has also been studied under other channel and network models. For a tandem of packet-erasure links with acknowledgment feedback, the information velocity and associated error exponents were characterized in \cite{Domanovitz22Erasure} for both single-packet transmission and streaming.\footnote{Related questions concerning the transmission delay of coding schemes over erasure line networks were studied earlier in \cite{Pakzad05,Dikaliotis09}.} For a tandem of Gaussian channels with local feedback, lower bounds on the information velocity and bounds on the error probability were established in \cite{Domanovitz24Gaussian}. More recently, the information velocity over a tandem of binary erasure channels was studied in \cite{ChenWang26} under various assumptions on the availability of erasure state information.  We compare our results for the binary erasure channel with those of \cite{Domanovitz22Erasure,ChenWang26} in Section~\ref{sec:bec}. The notion of information velocity has also been studied in the distinct setting of spatial wireless networks \cite{IyerVaze17}.

Another related line of work concerns the optimal error exponent when the number of hops is fixed and the transmission time tends to infinity. Following the initial study of two-hop relaying over BSCs in \cite{Huleihel19} (see also \cite{JogLoh21} for an equivalent formulation of teaching and learning), subsequent works established exact characterizations of the optimal error exponent for single-bit transmission over binary-input channels \cite{Ling21Teaching,Ling24Binary} and for multi-bit transmission under suitable assumptions on the channel \cite{Ling23MultiBit}. Extensions beyond line networks were given in \cite{Ling24Maxflow,WangLove23}, which established max-flow/min-cut characterizations of the optimal error exponent for various classes of noisy networks.  While these works are different from the present paper in that they concern networks of a fixed size, some connections of the two-hop problem with information velocity are discussed in \cite{Huleihel19}.

{\bf Contributions.} Our first result (Theorem~\ref{thm:main}) establishes the existence of the limit in \eqref{eq:iv} for general DMCs, and gives a multi-letter characterization in terms of the optimal single-bit error probabilities over finite chains.  We show that the information velocity does not depend on the fixed target error probability, and we further strengthen this finding by establishing an exponential phase transition:
\begin{itemize}
	\item For any fixed velocity strictly below the information velocity, the optimal error probability decays exponentially in $m$;
	\item For any fixed velocity strictly above the information velocity, the improvement over random guessing decays exponentially in $m$.
\end{itemize}
% Our proof is based on a coupling of the two conditional laws (given $\Theta = 0$ or $\Theta = 1$) of the received symbols at an intermediate node, making use of the notion of maximal agreement coupling \cite{Vollering16,Ernst19MEXIT}. 
Our second result (Theorem~\ref{thm:multi_bit} and Corollary~\ref{cor:sublinear_messages}) extends these findings to growing message sizes. In particular, every velocity strictly below the critical velocity $v(W)$ permits the transmission of $\Theta(m)$ bits (with a sufficiently small implied constant) with exponentially small error probability, and the critical velocity remains unchanged for any sublinear number of bits (i.e., $k=o(m)$).

We give several applications of these results in Section~\ref{sec:applications}. For the binary erasure channel (BEC), we obtain the exact information velocity for all sublinear message lengths, complementing the results of \cite{Domanovitz22Erasure,ChenWang26}. For the BSC with crossover probability $p$, we show that the upper bound $v(W)\leq(1-2p)^2$ based on the strong data processing inequality (SDPI) \cite{Lin22Velocity} is not tight for any value of $p \in \big(0,\frac{1}{2}\big)$.  For general DMCs, we provide further connections between our characterization and classical contraction coefficients.  We also give an alternative characterization of the information velocity based on achievable error probabilities over finite chains, and establish continuity of the information velocity with respect to the entries of $W$.  Finally, we briefly discuss computational aspects in Section \ref{sec:computational}.

{\bf Note on concurrent work:} In concurrent work \cite{AgenticVelocity}, an explicit improvement to the SDPI-based converse for the BSC was obtained using a distinct approach based on martingale variance bounds.  In contrast with our result establishing the non-tightness of the SDPI-based converse as a consequence of our general characterization, \cite{AgenticVelocity} gives an explicit quantitative improvement. To the best of our knowledge, there is otherwise little overlap in the main results and proof techniques.

\section{Main Results} \label{sec:main_results}

Before stating our main results, we introduce some further useful definitions that will be used throughout the paper.

\subsection{Preliminaries}

We will frequently make use of the total variation distance:
\begin{equation}
	\TV(P,Q)=\frac12\sum_y|P(y)-Q(y)|=1-\sum_y\min\{P(y),Q(y)\} \label{eq:TV}
\end{equation}
For any fixed $m$ and $n$, let $P_0$ and $P_1$ denote the distributions of the decoder's received sequence $H_m(n)$ given $\Theta=0$ and $\Theta=1$, respectively, for a given choice of the encoding functions $\{f_{i,j}\}$.  By a standard result in binary hypothesis testing (e.g., see \cite[Ch.~14]{PolyanskiyWu}), the optimal binary decision rule attains an error probability of $\frac12(1-\TV(P_0,P_1))$, and this equals $e_m(n)$ (see \eqref{eq:error_one_bit}) upon minimizing over all encoding functions. Throughout the paper, it will be convenient to work with the following equivalent quantity:
\begin{equation}
    F_m(n):=1-2e_m(n)=\max_{\{f_{i,j}\}}\TV(P_0,P_1).
    \label{eq:testing_advantage}
\end{equation}
Here the maximum exists since there are only finitely many choices of the encoding functions for fixed $m$ and $n$.  Intuitively, $F_m(n)$ measures how distinguishable the two received decoder sequences (corresponding to the two $\Theta$ values) are in an optimal protocol.  The following lemma establishes some elementary properties of $F_m(n)$.

\begin{lemma}
	\label{lem:F_properties}
    Consider any DMC $W$ having positive channel capacity.  
	For each $m\geq 1$, the function $F_m(n)$ satisfies the following properties:
	\begin{enumerate}
		\item[(i)] $F_m(n)$ is non-decreasing in $n$;
		\item[(ii)] $F_m(n)=0$ for $n<m$;
		\item[(iii)] $F_m(n)\to 1$ as $n\to\infty$ with $m$ fixed.
	\end{enumerate}
\end{lemma}
\begin{proof}
	For (i), any protocol with transmission time $n$ can also be used with transmission time $n+1$ by ignoring the additional time step. Hence, $e_m(n+1)\leq e_m(n)$, which implies $F_m(n+1)\geq F_m(n)$. 
	For (ii), since each hop incurs a unit time delay, the decoder's observations are independent of $\Theta$ for $n<m$, giving $e_m(n)=\frac12$ and hence $F_m(n)=0$.
	
    For (iii), since $W$ has positive capacity, there exist two inputs $x_0,x_1$ with distinct output distributions $W_{x_0}:=W(\cdot|x_0)$ and $W_{x_1}:=W(\cdot|x_1)$. Let $h=\lfloor n/m\rfloor$, and consider using a length-$h$ binary repetition code via these two inputs on each link in turn. By the standard Bhattacharyya bound (e.g., see \cite[Ch.~16]{PolyanskiyWu}), the conditional error probability on each link under the optimal binary test is at most $\xi^h$, where $\xi$ is the Bhattacharyya coefficient:
    \begin{equation}
        \xi=\sum_{y\in\mathcal{Y}}\sqrt{W_{x_0}(y)W_{x_1}(y)}<1, \label{eq:xi}
    \end{equation}
    with the strict inequality holding since $W_{x_0}\neq W_{x_1}$. A union bound over the $m$ links then gives $e_m(n)\leq m\xi^{\lfloor n/m\rfloor}$ for $n\geq m$. Hence, $e_m(n)\to 0$ as $n\to\infty$ with $m$ fixed, or equivalently, $F_m(n)\to 1$.
\end{proof}

Lemma \ref{lem:F_properties} implies that $\{F_m(n)\}_{n \ge 0}$ is a valid cumulative distribution function (CDF) over the non-negative integers.  Accordingly, it will be convenient to introduce an auxiliary integer-valued random variable $T_m$ having this CDF:
\begin{equation}
    \p(T_m\leq n)=F_m(n)=1-2e_m(n),\quad \text{~~for all~~}n = 0,1,2,\dotsc \label{eq:define_T}
\end{equation}
Note that the right-hand side contains the optimal error probability $e_m(n)$, but a different protocol may achieve this optimum for each transmission time $n$.  To interpret this definition, recall that $n_\epsilon^*(m,W)$ denotes the minimum number of time steps required to attain an error probability of at most $\epsilon$. Supposing that the target error probability is itself chosen uniformly at random, i.e., $U\sim\mathrm{Unif}(0,\frac12)$ (independent of the message and channel noise), we have
\begin{align}
	\p\big(n_U^*(m,W)\leq n\big)
	=\p\big(e_m(n)\leq U\big) 
	=1-2e_m(n)=F_m(n).
\end{align}
Hence, $T_m$ has the same distribution as the minimum transmission time for a uniformly random target error probability in the case of $m$ hops.  Our analysis will establish that $T_m/m$ concentrates around a constant as $m\to\infty$, implying that $n_\epsilon^*(m,W)/m$ converges to the same limit for every fixed $\epsilon\in(0,\frac12)$, and hence that the information velocity is independent of $\epsilon$.

We have $T_m\geq m$ almost surely by Lemma \ref{lem:F_properties}, and summing the tail probabilities gives
\begin{equation}
    \e[T_m]=\sum_{t=0}^{\infty}\p(T_m>t)=2\sum_{t=0}^{\infty}e_m(t)<\infty, \label{eq:mean_testing_time}
\end{equation}
where finiteness follows from the exponential decay of $e_m(n)$ for fixed $m$, which we established in the proof of Lemma \ref{lem:F_properties}. As we will see in Section~\ref{sec:coupling}, working with $T_m$ makes it possible to relate the optimal error probabilities of a long chain to those of its shorter constituent chains, without having to characterize the optimal protocols themselves.

\subsection{Information Velocity for a Single Bit}

We are now in a position to state our first main result. Here and subsequently, it will be convenient to parameterize the transmission time as $n=\lfloor bm\rfloor$, where $b$ represents the asymptotic delay per hop, corresponding to a velocity of $1/b$.  All omitted proofs in this section are deferred to Section \ref{sec:main_proofs}.

\begin{theorem} \label{thm:main}
    For any DMC $W$ having positive channel capacity, define
    \begin{equation}
        a(W):=\sup_{r\geq 1}\frac{\e[T_r]}{r}=\sup_{r\geq 1}\frac{2}{r}\sum_{t=0}^{\infty}e_r(t), \label{eq:delay_sup}
    \end{equation}
    where $T_r$ is the random variable defined via its CDF in \eqref{eq:define_T}, and $e_r(\cdot)$ is the optimal $r$-hop error probability defined in \eqref{eq:error_one_bit}. Then $1\leq a(W)<\infty$, and for every fixed $\epsilon\in(0,\frac12)$, the limit $\lim_{m\to\infty}\frac{m}{n^*_\epsilon(m,W)}$ exists and equals
    \begin{equation}
        v(W)=\frac{1}{a(W)}. \label{eq:velocity_formula}
    \end{equation}
    Moreover, for any fixed $b>0$ with $b\ne a(W)$, there exists $c>0$ such that the following statements hold for all sufficiently large $m$:
    \begin{itemize}
        \item \emph{(Converse)} If $b<a(W)$, then
        \begin{align}
            \tfrac12-e_m(\lfloor bm\rfloor)\leq e^{-cm}. \label{eq:fast_side}
        \end{align}
        \item \emph{(Achievability)} If $b>a(W)$, then
        \begin{align}
            e_m(\lfloor bm\rfloor)\leq e^{-cm}. \label{eq:slow_side}
        \end{align}
        % and the same upper bound can also be obtained under the maximal error criterion.
    \end{itemize}
\end{theorem}

As a by-product of the proof of Theorem~\ref{thm:main} (via the superadditivity property discussed below), we also obtain the following limiting expression for $a(W)$:
\begin{equation}
    a(W)=\lim_{m\to\infty}\frac{2}{m}\sum_{t=0}^{\infty}e_m(t). \label{eq:delay_limit}
\end{equation}
The first part of Theorem~\ref{thm:main} characterizes the optimal velocity as $1/a(W)$, with its independence from $\epsilon\in(0,\frac12)$ being analogous to the \emph{strong converse} in channel coding (e.g., see \cite[Ch.~22]{PolyanskiyWu}). The second part characterizes an exponential phase transition at $v(W)$: At any fixed velocity strictly below $v(W)$, an exponentially small error probability is attainable, whereas at any fixed velocity strictly above $v(W)$, the optimal error probability approaches that of random guessing exponentially fast. This parallels the exponential decay of the error probability below capacity, and of the success probability above capacity, in channel coding (e.g., see \cite[Ch.~22]{PolyanskiyWu}).
% The theorem does not address the behavior at $n=\lfloor a(W)m\rfloor$. The quantity $a(W)$ is the asymptotic transmission time per hop, so it is convenient to work with the ratio $b=\frac{n}{m}$ (rather than $\frac{m}{n}$) in the proofs.

To gain some intuition for the expression in \eqref{eq:delay_sup}, consider the case of a noiseless binary channel, for which we trivially have $e_r(t)=\frac12$ for $t<r$ and $e_r(t)=0$ for $t\geq r$. In this case, $\e[T_r]=2\sum_{t=0}^{\infty}e_r(t)=r$ is precisely the time required to transmit the bit, and we obtain $v(W) = 1$. More generally, for noisy channels, $\mathbb E[T_r]$ provides an analogous measure of transmission delay, with each time step contributing $2e_r(t)$ to the total.  Our analysis in Section~\ref{sec:coupling} establishes a stochastic domination property of $T_r$ that implies the superadditivity of $\e[T_r]$ in $r$, which motivates the appearance of the supremum of $\e[T_r]/r$ in  \eqref{eq:delay_sup}.\footnote{However, our proof relies on the stronger stochastic domination property to ensure that $T_m/m$ concentrates around $a(W)$ and thereby establish that the target error probability $\epsilon$ does not impact the information velocity.}

Intuitively, superadditivity states that the transmission delay over the entire chain is at least the sum of the transmission delays over the two subchains in isolation. This is natural given that when the second subchain is considered in isolation its source has perfect knowledge of the message, whereas in the original chain the corresponding relay must rely on noisy observations. However, establishing this property is non-trivial, since a relay can begin forwarding information about the message even before it can reliably decode it.

% To gain some intuition for the characterization in \eqref{eq:delay_sup}, consider a hypothetical setting in which $e_r(t)=\frac12$ for $t<t_0$ and $e_r(t)=0$ for $t\geq t_0$. In this case, there is an unambiguous notion of the time required to transmit the bit, namely $t_0$, and we have $\e[T_r]=2\sum_{t=0}^{\infty}e_r(t)=t_0$. More generally, when the error probability decreases gradually with the transmission time, we can think of $\e[T_r]$ as the location of a step function having the same area under its error probability curve. Accordingly, $\e[T_r]/r$ can be viewed as a measure of the delay per hop over a chain of length $r$.

A notable feature of \eqref{eq:delay_sup} is that it gives upper bounds on $v(W)$ (i.e., converse results) from finite-chain problems. Specifically, since all the terms in the sum are nonnegative, we have
\begin{equation}
    a(W)=\sup_{r,N\geq 1}\frac{2}{r}\sum_{t=0}^{N-1}e_r(t), \label{eq:delay_finite_sup}
\end{equation}
which we can lower bound by fixing any $(r,N)$ and lower bounding the corresponding optimal error probabilities $\{e_r(t)\}_{t=0}^{N-1}$. We take this approach for the BSC in Section~\ref{sec:bsc}, showing that $r=1$ recovers the converse based on the strong data-processing inequality \cite{Lin22Velocity}, and that $r=2$ yields a strict improvement. We further examine the $r=1$ converse for general DMCs in Section~\ref{sec:single_hop}.  
In Proposition~\ref{prop:finite_codes} in Section \ref{sec:finite_codes}, we give a complementary characterization based on achievable error probabilities for finite chains, and discuss the implications of the two characterizations on the computability of $v(W)$.

\subsection{Growing Message Lengths}

The following theorem extends the two exponential bounds in Theorem~\ref{thm:main} to the case of $k \ge 2$ message bits.

\begin{theorem} \label{thm:multi_bit}
For any DMC $W$ having positive channel capacity, letting $a(W)$ be as in \eqref{eq:delay_sup}, we have the following:
\begin{enumerate}[label=(\roman*)]
    \item \emph{(Converse)} For any fixed $0<b<a(W)$, there exist constants $c>0$ and $m_0$ such that, for all $m\geq m_0$, $n\leq bm$, and $k\geq 1$,
    \begin{equation}
        1-e_{m,k}(n)\leq 2^{-k}+(1-2^{-k})e^{-cm}. \label{eq:multibit_converse}
    \end{equation}
    \item  \emph{(Achievability)} For any fixed $b>a(W)$, there exist constants $c,\rho>0$ and $m_0$ such that, for all $m\geq m_0$ and $1\leq k\leq\rho m$, we have
	\begin{equation}
		e_{m,k}(\lfloor bm\rfloor)\leq e^{-cm}.
		\label{eq:multibit_ach}
	\end{equation}
    Moreover, the same statement holds for the optimal maximal error probability $e_{m,k}^{\max}(\lfloor bm\rfloor)$.
\end{enumerate}
\end{theorem}

In \eqref{eq:multibit_converse}, the term $2^{-k}$ is the success probability of random guessing, and the bound holds regardless of how $k$ depends on $m$. On the other hand, \eqref{eq:multibit_ach} shows that at any fixed velocity strictly below $v(W)$, it is possible to reliably transmit $\Theta(m)$ bits, or equivalently, to attain a positive communication rate. % The permissible number of bits per hop (given by $\rho$ in part (ii)) may depend on $W$ and on the velocity; the theorem does not characterize the information velocity for an arbitrary fixed linear message length. 
These findings further imply that if $k=o(m)$, then the maximum attainable velocity is unchanged from the case $k=1$, as we formally state in the following corollary.

\begin{cor} \label{cor:sublinear_messages}
For any sequence $1\leq k_m=o(m)$ and any fixed $\epsilon\in(0,\frac12)$, the minimum transmission time $n_m^*$ for transmitting $k_m$ bits with average error probability at most $\epsilon$ satisfies
\begin{equation}
    \lim_{m\to\infty}\frac{m}{n_m^*}=v(W). \label{eq:sublinear_velocity}
\end{equation}
Moreover, this result can be strengthened as follows:
\begin{itemize}
	\item The same limit holds when $n_m^*$ is defined with respect to the maximal error probability instead of the average error probability.
	\item Under either error criterion, the same limit holds for any sequence of error tolerances $0<\epsilon_m<1-2^{-k_m}$ satisfying
	\begin{gather}
		\log\frac{1}{\epsilon_m}=o(m), \label{eq:error_tolerance_reliable}\\
		\log\frac{1}{1-\epsilon_m-2^{-k_m}}=o(m). \label{eq:error_tolerance_guess}
	\end{gather}
\end{itemize}
\end{cor}

The last part of this corollary shows that we can allow $\epsilon_m$ to tend to zero, or to approach the error probability of random guessing, provided that the rate of approach is subexponential in $m$.

\section{Proofs of Main Results} \label{sec:main_proofs}

In this section, we prove Theorems \ref{thm:main} and \ref{thm:multi_bit} jointly. We start with a coupling argument in Section \ref{sec:coupling} that underlies the multi-letter characterization.  Section \ref{sec:concentration} establishes the exponential converse and vanishing-error achievability statements, and Section \ref{sec:amplification} establishes the stronger exponential decay in the achievability part.  The proof of Corollary \ref{cor:sublinear_messages} is given in Section \ref{sec:pf_corollary}.

\subsection{A Coupling Inequality for Finite Chains} \label{sec:coupling}

In view of the supremum over chain lengths in \eqref{eq:delay_sup}, a natural goal is to establish a superadditivity property for $\e[T_r]$, since this would ensure that $\e[T_r]/r$ converges to its supremum as $r\to\infty$.  (See also the intuition for superadditivity discussed following Theorem \ref{thm:main}.)  We will establish a stronger stochastic domination property by relating $F_{r+s}(n)$ to the two functions $F_r(\cdot)$ and $F_s(\cdot)$. 

To achieve this, consider the received sequences at node $r$ under the two possible values of $\Theta$ in an $(r+s)$-hop setting. If these sequences are identical up to a given time, then node $r$ transmits identical symbols under both hypotheses up to that time, leaving fewer time steps for the remaining $s$ hops to distinguish the two hypotheses. Accordingly, to obtain an upper bound on $F_{r+s}(n)$, we seek a \emph{coupling}\footnote{A coupling of two probability distributions $P$ and $Q$ is a pair of random variables $(A,B)$ whose marginal distributions are $P$ and $Q$, respectively, but whose joint distribution is otherwise arbitrary.} of the two sequences in which the first disagreement occurs as late as possible. More formally, we seek to minimize the probability of disagreement by time $t$ simultaneously for every $t$. The following form of maximal agreement coupling \cite{Vollering16,Ernst19MEXIT} provides exactly this property.

\begin{lemma}[Maximal agreement coupling \cite{Vollering16,Ernst19MEXIT}] \label{lem:agreement}
For any two probability distributions $P,Q$ over length-$n$ strings on a common finite alphabet $\mathcal{Y}$, there is a coupling $(A,B)$ of $P,Q$ such that, for every $0\leq t\leq n$, we have
\begin{equation}
    \p(A_{1:t}\ne B_{1:t})=\TV(P_{1:t},Q_{1:t}), \label{eq:prefix_coupling}
\end{equation}
where $A_{1:t}$ and $B_{1:t}$ denote the length-$t$ prefixes, and $P_{1:t}$ and $Q_{1:t}$ are their marginal distributions.
\end{lemma}

For completeness, we provide a self-contained proof in Appendix \ref{app:coupling}.   The idea is to first assign as much probability mass as possible to pairs of identical strings, then to pairs agreeing on the first $n-1$ symbols, and so on. Prioritizing longer prefixes in this manner allows the maximum possible agreement probability to be attained simultaneously for all prefix lengths.  % Note that for any coupling, we necessarily have $\p(A_{1:t}\neq B_{1:t})\geq\TV(P_{1:t},Q_{1:t})$, and the significance of Lemma~\ref{lem:agreement} is that equality can be attained simultaneously for all $t$.

Recall that $T_m$ is defined via its CDF in \eqref{eq:define_T}. In the following, we write $T\sucst T'$ to denote stochastic domination, meaning that $\p(T\leq t)\leq\p(T'\leq t)$ for all $t$.  Using the maximal agreement coupling of Lemma~\ref{lem:agreement}, we proceed to establish a stochastic domination property relating $T_{r+s}$ to $T_r$ and $T_s$, which is central to our analysis.

\begin{lemma} \label{lem:convolution}
    For any $r,s\geq 1$, we have
    \begin{equation}
        T_{r+s}\sucst T_r+\widetilde{T}_s, \label{eq:stochastic_superadditivity}
    \end{equation}
    where $\widetilde{T}_s$ is independent of $T_r$ and has the same distribution as $T_s$.  Moreover, \eqref{eq:stochastic_superadditivity} holds if and only if the following is true for every integer $n\geq 0$:
    \begin{equation}
        F_{r+s}(n)\leq\sum_{i=1}^{n}\big(F_r(i)-F_r(i-1)\big)F_s(n-i). \label{eq:convolution}
    \end{equation}
\end{lemma}

\begin{proof}
    We fix a deterministic protocol for transmitting one bit over $r+s$ hops in $n$ time steps, and proceed to analyze the first $r$ hops and then the last $s$ hops.
    
    \textbf{The first $r$ hops.} We apply Lemma~\ref{lem:agreement} to the two conditional distributions of the node-$r$ received sequence $H_r(n)$ (see \eqref{eq:history}) given $\Theta=0$ and $\Theta=1$. Let $(A,B)$ denote the resulting pair of length-$n$ coupled sequences, with $A$ corresponding to $\Theta=0$ and $B$ to $\Theta=1$. We define their first disagreement time as
    \begin{equation}
        \tau=\min\big\{i\in\{1,\ldots,n\}:A_i\ne B_i\big\}, \label{eq:J}
    \end{equation}
    with the convention that $\tau=\infty$ if $A=B$. For every $0\leq t\leq n$, we have
    \begin{align}
        \p(\tau\leq t)
        &=\p(A_{1:t}\ne B_{1:t}) \label{eq:Jt_step1}\\
        &=\TV\big(P_{H_r(t)|\Theta=0},P_{H_r(t)|\Theta=1}\big) \label{eq:Jt_step2}\\
        &\leq F_r(t), \label{eq:J_cdf}
    \end{align}
    where \eqref{eq:Jt_step1} follows from \eqref{eq:J}, \eqref{eq:Jt_step2} follows from Lemma~\ref{lem:agreement}, and \eqref{eq:J_cdf} follows by restricting the encoding functions to the first $r$ hops and the first $t$ time steps; by applying an optimal binary decision rule at node $r$, this gives a valid $r$-hop protocol, so the inequality follows from \eqref{eq:testing_advantage}.
    
    \textbf{The last $s$ hops.} We now consider how much time remains for the two messages to be distinguished at node $r+s$ after the first disagreement at node $r$.
    We let $u\in\mathcal{Y}^n$ represent a generic length-$n$ received sequence at node $r$, and let $Q_u$ denote the distribution of $H_{r+s}(n)$ induced by fixing $H_r(n)=u$. Formally, $Q_u$ is the distribution resulting from the following:
    \begin{itemize}
    	\item Node $r$ transmits $x_{i,r}(u)=f_{i,r}(u_{1:i-1})$ for $i=1,\ldots,n$.
    	\item All relays $j\in\{r+1,\ldots,r+s-1\}$ retain their original encoding functions.
    	\item The transmissions of nodes $j<r$ have no further influence on $H_{r+s}(n)$ once $u$ is fixed.
    \end{itemize}
  	Since there is no feedback, the channel noise on the last $s$ hops is independent of $H_r(n)$. Hence, even after conditioning on $\Theta=\theta$ and $H_r(n)=u$, the last $s$ hops follow their original channel law, giving
  	\begin{equation}
		P_{H_{r+s}(n)\mid H_r(n)=u,\Theta=\theta}=Q_u. \label{eq:Qu_property}
  	\end{equation}
    In the remainder of this part of the analysis (labeled ``The last $s$ hops''), we establish the following claim: \emph{For any realization $(a,b)$ of $(A,B)$ with $\tau=t<\infty$, we have}
    \begin{equation}
        \TV(Q_a,Q_b)\leq F_s(n-t). \label{eq:tv_fixed_pair}
    \end{equation}
    Intuitively, this claim states that when node $r$ can only transmit different symbols after time $t$, the decoder's distinguishing power is limited by what can be achieved over the last $s$ hops in the remaining $n-t$ time steps.
    
    Towards establishing this claim, we first observe that since $a_{1:t-1}=b_{1:t-1}$, the strictly causal encoding rule in \eqref{eq:encoders} gives
    \begin{equation*}
        x_{i,r}(a)=x_{i,r}(b),\qquad i=1,\ldots,t.
    \end{equation*}
    As a result, the first disagreement at node $r$ (at time $t$) can only affect its transmissions from time $t+1$ onwards, so the two received sequences $u=a$ and $u=b$ induce the same joint distribution on the following histories (recalling $H_j(i)$ defined in \eqref{eq:history}):
    \begin{equation*}
        \mathcal{H}(t)=\big(H_{r+1}(t),\ldots,H_{r+s}(t)\big).
    \end{equation*}
    If $t=n$, this already gives $Q_a=Q_b$, which trivially ensures \eqref{eq:tv_fixed_pair} since $F_s(0)=0$.
    
    For $t<n$, fix any realization $h=(h_{r+1},\ldots,h_{r+s})$ of $\mathcal{H}(t)$ having positive probability under this common distribution. We show that, conditioned on $\mathcal{H}(t)=h$, the remaining transmissions can be reproduced by some $s$-hop protocol of duration $n-t$. Since the channels are memoryless, the channel uses on the last $s$ hops after time $t$ still follow the original DMC law $W$. We specify the encoding functions for the (hypothetical)  $s$-hop protocol as follows.
    \begin{itemize}
        \item Node $r$ now acts as the source. For message $0$ it sends the fixed sequence $(x_{i,r}(a))_{i=t+1}^n$, and for message $1$ it sends $(x_{i,r}(b))_{i=t+1}^n$.\footnote{This is a reduction for analysis purposes, and does not imply that node $r$ knows the message in the original protocol.}
        \item Each relay $j\in\{r+1,\ldots,r+s-1\}$ applies its original encoding function after prepending $h_j$ to its new observations. Specifically, at time $i\in\{1,\ldots,n-t\}$ of the new protocol, it uses
        \begin{equation*}
            \widetilde f_{i,j}(y^{i-1})=f_{t+i,j}(h_j,y^{i-1}).
        \end{equation*}
		Since $h_j$ is fixed and common to both messages, this is a valid strictly causal encoding function.
    \end{itemize}
    By \eqref{eq:testing_advantage}, the total variation distance between the two laws of the destination's $n-t$ new observations is at most $F_s(n-t)$. Prepending the same fixed sequence $h_{r+s}$ to these observations leaves this distance unchanged. Hence, the $F_s(n-t)$ upper bound holds for the full length-$n$ observations conditional on $\mathcal{H}(t)=h$. Averaging over the common distribution of $\mathcal{H}(t)$ and using the convexity of total variation distance gives \eqref{eq:tv_fixed_pair}, thus proving the claim.
    
    \textbf{Combining the bounds.} Let $P_\theta$ denote the distribution of $H_{r+s}(n)$ given $\Theta=\theta$ in the original protocol. By \eqref{eq:Qu_property} and the marginals $A\sim P_{H_r(n)|\Theta=0}$ and $B\sim P_{H_r(n)|\Theta=1}$, we have $P_0=\e[Q_A]$ and $P_1=\e[Q_B]$. Hence, by the convexity of total variation distance and \eqref{eq:tv_fixed_pair}, we have
    \begin{equation}
        \TV(P_0,P_1)\leq\e[\TV(Q_A,Q_B)]\leq\e[F_s(n-\tau)], \label{eq:tv_cond_bound}
    \end{equation}
    where we take $F_s(n-\tau)=0$ when $\tau=\infty$ (in which case $A=B$).
    
    We now seek to upper bound $\e[F_s(n-\tau)]$.  Observe that the bound $\p(\tau\leq t)\leq F_r(t)$ in \eqref{eq:J_cdf} extends to $t>n$, since the left-hand side is then the same as that of $t=n$ whereas $F_r$ is non-decreasing.  Since $F_r(t)$ is the CDF of $T_r$, we conclude that $\tau\sucst T_r$.   
    Defining $F_s(t)=0$ for $t<0$, we then observe that
    \begin{align}
        \e[F_s(n-\tau)]&\leq\e[F_s(n-T_r)] \label{eq:step_tau}\\
        &=\p(T_r+\widetilde{T}_s\leq n) \label{eq:step_Ttilde}\\
        &=\sum_{i=1}^n\big(F_r(i)-F_r(i-1)\big)F_s(n-i), \label{eq:conv_sum}
    \end{align}
    where \eqref{eq:step_tau} applies $\tau\sucst T_r$ and the fact that $F_s(n-i)$ is non-increasing in $i$, \eqref{eq:step_Ttilde} follows from the independence of $T_r$ and $\widetilde{T}_s$ and the definition in \eqref{eq:define_T}, and \eqref{eq:conv_sum} follows from the convolution formula with $\p(T_r=i)=F_r(i)-F_r(i-1)$.
    
    {\bf Wrapping up.} Since \eqref{eq:tv_cond_bound}--\eqref{eq:conv_sum} hold for any protocol over the $(r+s)$-hop chain, maximizing $\TV(P_0,P_1)$ over the encoding functions and applying \eqref{eq:testing_advantage} yields \eqref{eq:convolution}.  Moreover, by \eqref{eq:define_T} and \eqref{eq:conv_sum}, the two sides of \eqref{eq:convolution} are the CDFs of $T_{r+s}$ and $T_r+\widetilde{T}_s$, respectively, evaluated at $n$. Hence, \eqref{eq:convolution} is equivalent to the stochastic domination in \eqref{eq:stochastic_superadditivity}.
\end{proof}

Note in particular that summing the tail probabilities in \eqref{eq:stochastic_superadditivity} gives the superadditivity property $\e[T_{r+s}]\geq\e[T_r]+\e[T_s]$. However, in the following subsection we will crucially use the stronger property of stochastic domination, rather than just superadditivity of the means.

\subsection{Exponential Converse and Vanishing-Error Achievability} \label{sec:concentration}

The following lemma establishes the exponential converse bound in \eqref{eq:fast_side}, as well as a concentration result that will lead to vanishing-error achievability, though without an exponential decay guarantee at this stage.

\begin{lemma} \label{lem:concentration}
Consider $a(W)$ as defined in \eqref{eq:delay_sup}.  For every fixed $0<b<a(W)$ there is a constant $c>0$ such that $\p(T_m\leq bm)\leq e^{-cm}$ for all sufficiently large $m$. Moreover, we have $1\leq a(W)<\infty$ and
\begin{equation}
    \e\left[\left|\frac{T_m}{m}-a(W)\right|\right]\longrightarrow0. \label{eq:L1_concentration}
\end{equation}
\end{lemma}

\begin{proof}
We establish the respective claims as follows.
	
{\bf Proof of exponential converse.} By Lemma~\ref{lem:convolution}, for any $r < m$ we have $T_m\sucst T_r+\widetilde T_{m-r}$, where $T_r$ and $\widetilde T_{m-r}$ are independent. Recursively applying the same bound to $\widetilde T_{m-r}$, $\widetilde T_{m-2r}$, and so on, and discarding the nonnegative remainder if $m$ is not divisible by $r$, we obtain
\begin{equation}
	T_m\sucst\sum_{j=1}^{\lfloor m/r\rfloor}T_r^{(j)},
\end{equation}
where $\{T_r^{(j)}\}$ are independent copies of $T_r$.  It then follows from the Chernoff bound that, for any $\lambda>0$,
\begin{equation}
    \p(T_m\leq bm)\leq e^{\lambda bm}\big(\e[e^{-\lambda T_r}]\big)^{\lfloor m/r\rfloor}. \label{eq:Chernoff}
\end{equation}
By the definition of the supremum in \eqref{eq:delay_sup}, for any $b < a(W)$, we can choose a fixed $r$ such that $b<\frac{\e[T_r]}{r}$.  Since
\begin{equation}
    \left.\frac{d}{d\lambda}\left(\lambda b+\frac{1}{r}\ln\e[e^{-\lambda T_r}]\right)\right|_{\lambda=0^+}=b-\frac{\e[T_r]}{r}<0,
\end{equation}
the right-hand side of \eqref{eq:Chernoff} is at most $e^{-cm}$ for some sufficiently small fixed $\lambda>0$ and $c>0$, and all sufficiently large $m$.  This proves the first claim.

{\bf Proof of $1\leq a(W)<\infty$.} 
The lower bound $a(W)\geq 1$ follows since $T_m\geq m$ almost surely, as we noted alongside \eqref{eq:mean_testing_time}. To establish finiteness, it suffices to show that one bit can be transmitted over $m$ hops with vanishing error in $n=\calO(m)$ time steps; having $a(W)=\infty$ would imply that the above-established exponential converse bound holds for every fixed $b>0$, contradicting the existence of such a protocol.

For a BSC with crossover probability $p<\frac12$, it is known that one bit can be transmitted over $m$ hops with vanishing error in $n=\calO(m)$ time steps \cite{schulman_1994,Lin22Velocity}. To extend this result to a general DMC $W$ of positive capacity, we re-use the repetition strategy from the proof of Lemma \ref{lem:F_properties}(iii). 
 Fix two inputs $x_0,x_1$ such that $W(\cdot|x_0)\neq W(\cdot|x_1)$. As a preliminary argument, consider transmitting a bit $\theta\in\{0,1\}$ over a single link by repeating $x_\theta$ for a sufficiently large constant number of time steps, followed by a binary hypothesis test. This yields a binary channel with conditional error probabilities $p_0,p_1$, both of which can be made below $1/2$ with sufficiently many repetitions (e.g., via the bound $\xi^h$ prior to \eqref{eq:xi}).  This produces a \emph{possibly asymmetric} binary channel, since $p_0$ and $p_1$ may differ.

To induce channel symmetry, we use an independent bit $U$ equiprobable on $\{0,1\}$, encode the mod-2 sum $\theta\oplus U$ instead of $\theta$, and apply the same mod-2 addition to the decoded bit. This yields an effective BSC with crossover probability $p=\frac12(p_0+p_1)<\frac12$. Applying the BSC protocol with independent invocations of this construction gives the desired vanishing-error guarantee with $n=\calO(m)$. While this protocol is not deterministic as described, there exists a fixed choice of the auxiliary random bits for which the average error probability is no greater than that of the randomized protocol.

{\bf Proof of concentration.} To understand the expected absolute value in \eqref{eq:L1_concentration}, we define $(x)_+=\max\{x,0\}$ and consider the decomposition $|x| = (x)_+ + (-x)_+$.  Writing $a=a(W)$, the first part of the lemma gives for any $\delta\in(0,a)$ that
\begin{equation}
    \limsup_{m\to\infty}\e\left[\left(a-\frac{T_m}{m}\right)_+\right]\leq\delta+a\limsup_{m\to\infty}\p\left(\frac{T_m}{m}<a-\delta\right)=\delta. 
\end{equation}
On the other hand, we have
\begin{align}
    \e\left[\left(\frac{T_m}{m}-a\right)_+\right]&=\e\left[\frac{T_m}{m}-a\right]+\e\left[\left(a-\frac{T_m}{m}\right)_+\right]\\
    &\leq\e\left[\left(a-\frac{T_m}{m}\right)_+\right],
\end{align}
where the equality uses $(x)_+=x+(-x)_+$, and the inequality follows from $\e[T_m/m]\leq a$ (due to the definition of $a$ in \eqref{eq:delay_sup}).  
Combining the preceding bounds via $|x| = (x)_+ + (-x)_+$, and taking $\delta\to 0$, we obtain \eqref{eq:L1_concentration}.
\end{proof}

Combining the expression for $\e[T_m]$ in \eqref{eq:mean_testing_time} with the concentration result in \eqref{eq:L1_concentration} and Jensen's inequality, we have
\begin{equation}
	\left|\frac{2}{m}\sum_{t=0}^{\infty}e_m(t)-a(W)\right|=\left|\e\left[\frac{T_m}{m}-a(W)\right]\right|\leq\e\left[\left|\frac{T_m}{m}-a(W)\right|\right]\to 0,
\end{equation}
which establishes the alternative expression for $a(W)$ in \eqref{eq:delay_limit}. 
We now proceed to show how Lemma \ref{lem:concentration} establishes several claims of Theorems \ref{thm:main} and \ref{thm:multi_bit}.
\medskip

\textbf{Consequences for Theorem \ref{thm:main}.}  
The lower-tail bound in Lemma~\ref{lem:concentration} directly gives the exponential converse in \eqref{eq:fast_side}. To establish vanishing-error achievability, we again use the concentration result in \eqref{eq:L1_concentration}, which gives for any $b>a(W)$ that
\begin{equation}
	e_m(\lfloor bm\rfloor)=\frac12\p(T_m>bm)\longrightarrow 0. \label{eq:vanishing_error}
\end{equation}
We proceed to combine the preceding findings to establish the existence of the information velocity and its characterization in \eqref{eq:velocity_formula}.  Fix any $\epsilon\in(0,\frac12)$ and $0<b_-<a(W)<b_+$. By \eqref{eq:fast_side} and \eqref{eq:vanishing_error}, for all sufficiently large $m$, the minimum transmission time $n^*_\epsilon(m,W)$ satisfies
\begin{equation}
    b_-<\frac{n^*_\epsilon(m,W)}{m}\leq b_+.
\end{equation}
Since $b_-$ and $b_+$ can be taken arbitrarily close to $a(W)$, we obtain $n^*_\epsilon(m,W)/m\to a(W)$.

We note that the achievability argument leading to \eqref{eq:vanishing_error} is based entirely on bounding the optimal error probability $e_m(n)$, without identifying any particular protocol. In contrast, in the proof of exponential achievability in Section \ref{sec:amplification}, we will give a specific procedure for extending a fixed finite-chain protocol to arbitrarily long chains.

\textbf{Exponential converse for Theorem \ref{thm:multi_bit}.} 
Before strengthening the achievability result to exponential decay (see Section \ref{sec:amplification}), we extend the exponential converse to multiple message bits (Theorem~\ref{thm:multi_bit}(i)). For a given protocol with $M=2^k$ messages, let $P_\theta$ denote the distribution of the received sequence $H_m(n)$ when message $\theta \in \{0,1\}^k$ is sent. Restricting the encoder to any two distinct messages $\theta,\theta'$ yields a valid single-bit protocol, and hence $\TV(P_\theta,P_{\theta'})\leq F_m(n)$ by \eqref{eq:testing_advantage}. Let $\mathcal{D}_\theta$ denote the decoding region of message $\theta$, and let $\theta_0$ be an arbitrary fixed message (e.g., all-zeros). The success probability is then bounded as follows:
\begin{align}
	\p(\hat{\Theta}=\Theta)&=\frac{1}{M}\sum_{\theta\in\{0,1\}^k}P_\theta(\mathcal{D}_\theta)\\
	&\leq\frac{1}{M}\sum_{\theta\in\{0,1\}^k}P_{\theta_0}(\mathcal{D}_\theta)+\frac{M-1}{M}F_m(n) \label{eq:split_Ptheta}\\
	&=\frac{1}{M}+\left(1-\frac{1}{M}\right)F_m(n), \label{eq:multibit_tv}
\end{align}
where \eqref{eq:split_Ptheta} uses $|P_{\theta}(\mathcal{D}_\theta) - P_{\theta_0}(\mathcal{D}_\theta)| \le \TV(P_\theta,P_{\theta_0})\leq F_m(n)$ for each $\theta\neq\theta_0$, and \eqref{eq:multibit_tv} uses that the decoding regions form a partition. By Lemma~\ref{lem:concentration} and \eqref{eq:define_T}, for $n\leq bm$ we have $F_m(n)\leq F_m(\lfloor bm\rfloor)\leq e^{-cm}$ for all sufficiently large $m$, and substituting into \eqref{eq:multibit_tv} establishes \eqref{eq:multibit_converse}.

\subsection{Achievability with Exponential Decay} \label{sec:amplification}

To establish exponentially vanishing error probability at any fixed velocity below $v(W)$, our approach is to partition the $m$-hop chain into segments of a fixed number of hops, each of which uses a 1-bit protocol to simulate a BSC with a sufficiently small crossover probability.  This allows us to apply a known BSC protocol over the longer chain.

We first state the formal guarantee obtained by combining an optimal ``inner'' 1-bit protocol for $W$ with a given ``outer'' $k$-bit protocol for BSCs.

\begin{lemma} \label{lem:grouping}
	Fix $p_0\in(0,\frac12)$, and let $r,B,L\geq 1$ be integers such that $Le_r(B)\leq p_0$. Consider any number of hops $m$ and number of bits $k$, and let $d=\big\lceil \frac{m}{rL}\big\rceil$. Suppose that there exists a protocol transmitting $k$ bits over a tandem of $d$ BSC$(p_0)$ links in $N$ time steps with average error probability at most $\epsilon$ (where $N \ge 1$ and $\epsilon \in [0,1]$ are arbitrary). Then, there exists a deterministic protocol for transmitting $k$ bits over the $m$-hop network (with channel $W$) attaining an average error probability at most $\epsilon$, and having the following transmission time:
	\begin{equation}
		n=B\big(N+d(L-1)\big). \label{eq:grouping_time}
	\end{equation}
\end{lemma}

We defer the detailed proof to Appendix~\ref{app:grouping}, and provide a brief overview here. For simplicity, suppose that $\frac{m}{rL}$ is an integer, and hence $m=rLd$. We divide the length-$m$ chain into $d$ groups of $L$ segments, with each segment consisting of $r$ hops. On each segment, we apply an optimal 1-bit protocol of duration $B$, whose average error probability is $e_r(B)$. By a symmetrization argument, we then obtain an effective BSC with crossover probability $e_r(B)$ on each segment. Hence, by directly forwarding the decoded bit from one segment to the next within each group, the probability of any error occurring across the $L$ segments is at most $Le_r(B)\leq p_0$. By introducing additional bit flips if necessary, we obtain $d$ independent BSC$(p_0)$ links, one per group. To control the overall transmission time, the key idea is to allow the 1-bit protocols on successive segments to run concurrently. Then, although each bit takes $LB$ physical time steps to traverse a group, a new bit can enter the group every $B$ time steps. As a result, the $N$ logical time steps of the given BSC protocol can be simulated in $BN$ physical time steps plus an additional delay of $B(L-1)$ per group.

To see the benefit of grouping, observe that for $m=rLd$, we can rewrite \eqref{eq:grouping_time} as
\begin{equation}
	\frac{n}{m}=\frac{B}{r}\left(1+\frac{N/d-1}{L}\right). \label{eq:benefit_grouping}
\end{equation}
Hence, even if the delay per hop $N/d$ of the BSC protocol is large, we can make the multiplicative overhead relative to $B/r$ small by choosing $L$ sufficiently large, provided that we maintain the assumption $Le_r(B)\leq p_0$.

We now specialize Lemma~\ref{lem:grouping} to a BSC protocol with exponentially vanishing error probability. The following lemma is a simple consequence of the main result of Rajagopalan and Schulman \cite[Thm.~1.1]{schulman_1994}; see Appendix~\ref{app:seed} for the details.

\begin{lemma} \label{lem:seed}
	For any fixed $p_0\in(0,\frac12)$, there exist an integer $A > 0$ and a constant $\gamma>0$ such that for any $d,k\geq 1$, there exists a deterministic protocol transmitting $k$ bits over a tandem of $d$ BSC$(p_0)$ links in at most $A(d+k)$ time steps, with average error probability at most $e^{-\gamma(d+k)}$.
\end{lemma}

Fix $p_0\in(0,\frac12)$, let $A$ and $\gamma$ be as in Lemma~\ref{lem:seed}, consider any $(r,B,L)$ satisfying $Le_r(B)\leq p_0$, and recall that $d=\lceil \frac{m}{rL}\rceil$. To obtain a maximal error guarantee for $k$ message bits, we first apply Lemma~\ref{lem:seed} with $k+1$ message bits. Substituting $N\leq A(d+k+1)$ and $\epsilon=e^{-\gamma(d+k+1)}$ into Lemma~\ref{lem:grouping} gives a deterministic protocol over $m$ hops with a transmission time satisfying
\begin{equation}
	n \le B\big((L-1)d+A(d+k+1)\big). \label{eq:grouping_time_exp}
\end{equation}
Writing $P_{\rm e}(\theta)$ for the conditional error probability (given $\Theta=\theta$) of this protocol, we have
\begin{equation}
	\frac{1}{2^{k+1}}\sum_{\theta\in\{0,1\}^{k+1}}P_{\rm e}(\theta)\leq e^{-\gamma(d+k+1)}.
\end{equation}
Hence, at least $2^k$ of the $2^{k+1}$ messages must satisfy $P_{\rm e}(\theta)\leq 2e^{-\gamma(d+k+1)}$. We retain $2^k$ such messages and relabel them by $\{0,1\}^k$, mapping any discarded decoder output to an arbitrary retained message. This cannot increase the conditional error probability of any retained message, and therefore ensures a maximal error guarantee of $2e^{-\gamma(d+k+1)}$.  
Substituting $d\leq \frac{m}{rL}+1$ into \eqref{eq:grouping_time_exp} and dividing by $m$, we obtain for fixed $r,B,L$ that
\begin{equation}
	\frac{n}{m}\leq\frac{B}{r}\left(1+\frac{A-1}{L}\right)+AB\frac{k}{m}+\calO\left(\frac{1}{m}\right), \label{eq:composition_delay}
\end{equation}
where the implied constant is independent of $m$ and $k$.

We now proceed to complete the achievability proof for Theorem~\ref{thm:multi_bit}. Fix $b>a(W)$, choose $b'\in(a(W),b)$, and then choose an integer $L$ sufficiently large that
\begin{equation}
	b'\left(1+\frac{A-1}{L}\right)<b. \label{eq:choose_L}
\end{equation}
By \eqref{eq:vanishing_error}, for a sufficiently large fixed $r$ and $B=\lfloor b'r\rfloor$, we have $Le_r(B)<p_0$. In addition, we have $B/r\leq b'$. We fix such $r$ and $B$ and choose $\rho>0$ sufficiently small that
\begin{equation}
	\frac{B}{r}\left(1+\frac{A-1}{L}\right)+AB\rho<b. \label{eq:choose_rho}
\end{equation}
In particular, all of $r,B,L$ and $\rho$ have been chosen independently of $m$. It follows from \eqref{eq:composition_delay} that for all sufficiently large $m$ and all $k\in\{1,\ldots,\lfloor\rho m\rfloor\}$, the transmission time in \eqref{eq:grouping_time_exp} is at most $\lfloor bm\rfloor$. By padding the protocol if necessary, we can take $n=\lfloor bm\rfloor$. In addition, since $d=\lceil m/(rL)\rceil\geq m/(rL)$, the maximal error probability is at most $2e^{-\gamma m/(rL)}\leq e^{-cm}$ for some constant $c>0$ and all sufficiently large $m$. This proves Theorem~\ref{thm:multi_bit}(ii), and taking $k=1$ also gives \eqref{eq:slow_side}, which completes the proof of Theorem~\ref{thm:main}.

\subsection{Proof of Corollary~\ref{cor:sublinear_messages} (Sublinear Message Lengths)} \label{sec:pf_corollary}

We prove the result for the more general case of varying error tolerances $\epsilon_m$, noting that any fixed $\epsilon\in(0,\frac12)$ satisfies both \eqref{eq:error_tolerance_reliable} and \eqref{eq:error_tolerance_guess}. Rearranging these two conditions, we find that for any fixed $c>0$ and all sufficiently large $m$, we have
\begin{equation}
    e^{-cm}<\epsilon_m<1-2^{-k_m}-e^{-cm}. \label{eq:epsilon_sandwich}
\end{equation}

To establish the converse part, fix $0<b<a(W)$. By Theorem~\ref{thm:multi_bit}(i), there exists $c>0$ such that for all sufficiently large $m$,
\begin{equation}
    e_{m,k_m}(\lfloor bm\rfloor)\geq 1-2^{-k_m}-e^{-cm}>\epsilon_m,
\end{equation}
where the strict inequality follows from \eqref{eq:epsilon_sandwich}. Hence, $n_m^*>\lfloor bm\rfloor$ under the average error criterion, and therefore also under the maximal error criterion.

To establish the achievability part, fix $b>a(W)$, and let $\rho,c>0$ be as in Theorem~\ref{thm:multi_bit}(ii). Since $k_m=o(m)$, we have $k_m\leq\rho m$ for all sufficiently large $m$. Hence, by Theorem~\ref{thm:multi_bit}(ii) and \eqref{eq:epsilon_sandwich},
\begin{equation}
    e_{m,k_m}(\lfloor bm\rfloor)\leq e^{-cm}<\epsilon_m.
\end{equation}
As noted in Theorem~\ref{thm:multi_bit}, the same also holds for $e^{\max}_{m,k_m}$, thus giving $n_m^*\leq\lfloor bm\rfloor$ under either criterion.

Since the converse result holds for every $0<b<a(W)$ and the achievability result holds for every $b>a(W)$, we conclude that $\lim_{m\to\infty}n_m^*/m=a(W)$ under both error criteria.

\section{Applications and Further Consequences} \label{sec:applications}

\subsection{Binary Erasure Channels} \label{sec:bec}

We first consider the case that $W$ is a BEC with erasure probability $p\in(0,1)$. 
In this case, we will see that the inequality of Lemma~\ref{lem:convolution} holds with equality for all $r,s,n$, and we can characterize the optimal error probability for a single bit exactly.  This is summarized in the following proposition, which is closely related to prior work \cite{Domanovitz22Erasure,ChenWang26} as we discuss below.

\begin{proposition} \label{prop:bec_profile}
Suppose that $W$ is a BEC with erasure probability $p$, and let $G_1,\ldots,G_m$ be independent geometric random variables with success probability $1-p$, taking values in $\{1,2,\ldots\}$. Then, the optimal $m$-hop error probability is given by
\begin{equation}
    e_m(n)=\frac12\p\left(\sum_{j=1}^mG_j>n\right), \label{eq:bec_profile}
\end{equation}
and the information velocity is $v(W)=1-p$.
\end{proposition}

\begin{proof}
We first characterize the 1-hop optimal error probability $e_1(n)$.  
For a single BEC used $n$ times, the event that all $n$ symbols are erased has probability $p^n$, regardless of the transmitted symbols, and on this event the error probability is $\frac12$. Transmitting the bit repeatedly attains error probability zero on the complement of this event, giving $e_1(n)=\frac12 p^n$. Hence, by the definitions in \eqref{eq:testing_advantage} and \eqref{eq:define_T}, we have $F_1(n)=1-p^n$, and $T_1$ follows a geometric distribution with success probability $1-p$. 

The converse part of \eqref{eq:bec_profile} then follows readily: 
Iterating Lemma~\ref{lem:convolution} recursively gives $T_m\sucst\sum_{j=1}^mG_j$, and again using \eqref{eq:define_T}, this yields $e_m(n)\geq\frac12\p(\sum_{j=1}^m G_j>n)$.

For the achievability part, let node $0$ transmit $\Theta$ at every time step. Each relay transmits $0$ until it first receives a $1$, after which it transmits $1$ at all subsequent time steps. The decoder outputs $1$ if it has received any $1$s, and outputs $0$ otherwise. If $\Theta=0$, the decoder is always correct. If $\Theta=1$, the time taken for the first $1$ to traverse each successive link is geometrically distributed with success probability $1-p$. In particular, if node $j$ first receives a $1$ at time $t$, its first attempt to forward it is at time $t+1$. Since the time at which node $j$ first receives a $1$ depends only on the channel noise on the preceding links, the geometric waiting times across the links are independent. Hence, conditioned on $\Theta=1$, the error probability is exactly $\p(\sum_{j=1}^m G_j>n)$. Averaging over $\Theta$ yields the achievability bound $e_m(n)\leq\frac12\p(\sum_{j=1}^m G_j>n)$, thus matching the converse bound and establishing \eqref{eq:bec_profile}.

It follows from \eqref{eq:define_T} and \eqref{eq:bec_profile} that $T_m$ has the same distribution as $\sum_{j=1}^mG_j$, and hence $\e[T_m]/m=1/(1-p)$ for all $m$. Applying Theorem~\ref{thm:main} therefore yields $v(W)=1-p$.
\end{proof}

The preceding proof shows that for the BEC, the auxiliary random variable $T_m$ admits a particularly simple interpretation: It has the same distribution as the time at which the first $1$ symbol reaches the destination (under the optimal $m$-hop protocol described above) when $\Theta=1$. Moreover, the independence of the geometric waiting times leads to the stochastic domination property in Lemma~\ref{lem:convolution} holding with equality.

The preceding result concerns transmission of a single bit. By Theorem~\ref{thm:multi_bit} and Corollary~\ref{cor:sublinear_messages}, the same limiting velocity $1-p$ is attained for any $k_m=o(m)$, even under the maximal error criterion and with any vanishing target error probability satisfying $\log(1/\epsilon_m)=o(m)$ (i.e., subexponential decay).
% Moreover, at any fixed velocity strictly below $1-p$, a sufficiently small positive multiple of $m$ bits can be transmitted with exponentially vanishing maximal error.

{\bf Comparison to prior work.} We highlight two related works on the information velocity of the BEC:
\begin{itemize}
	\item For a tandem of identical erasure channels, the information velocity $1-p$ was previously established in \cite[Thm.~III.1]{Domanovitz22Erasure} for single-packet transmission, and in \cite[Thm.~3.1]{ChenWang26} for single-bit transmission (among other settings). In particular, the probability that a packet has not reached the destination within $n$ time steps was shown in \cite[Eq.~(4)]{Domanovitz22Erasure} to be $\p\big(\sum_{j=1}^m G_j>n\big)$. Proposition~\ref{prop:bec_profile} recovers the same expression up to a factor of $\frac12$, which accounts for the possibility of guessing the bit correctly.
	\item In \cite{ChenWang26}, the information velocity over a tandem of erasure channels was studied under both local and global knowledge of the erasure states. The former setting coincides with ours, with each relay observing only the outputs of its incoming link (and hence the erasure states of that link). For identical links, the optimal velocity $1-p$ was established in \cite[Thm.~3.1]{ChenWang26} for constant message lengths, as well as polynomially growing message lengths $k_m=\Theta(m^\rho)$ with $\rho\in(0,\frac12)$ in the regime $\log(1/\epsilon_m)=o(m^{1-2\rho})$. Our findings extend this result to all $k_m=o(m)$ and to all vanishing error probabilities satisfying $\log(1/\epsilon_m)=o(m)$. We note that the results of \cite{ChenWang26} also cover heterogeneous erasure probabilities, which are beyond the scope of our work.
\end{itemize}

\subsection{Binary Symmetric Channel} \label{sec:bsc}

For the BSC with crossover probability $p$, the converse bound $v(W)\leq(1-2p)^2$ can be obtained via the strong data-processing inequality (SDPI) \cite{Lin22Velocity}. The following proposition shows that the $r=1$ term in \eqref{eq:delay_sup} recovers this bound, and that taking $r=2$ already suffices to obtain a strict improvement for all $p \in \big(0,\frac{1}{2}\big)$, thus establishing that the SDPI-based converse is not tight.

\begin{proposition} \label{prop:bsc}
For a chain of BSCs with crossover probability $p\in(0,\frac12)$, we have
\begin{equation}
    \e[T_1]=\frac{1}{(1-2p)^2},\qquad \e[T_2]>2\e[T_1], \label{eq:bsc_means}
\end{equation}
and hence, we have the strict inequality
\begin{equation}
    v(W)<(1-2p)^2. \label{eq:bsc_strict}
\end{equation}
\end{proposition}

\begin{proof}
We first note that once the two claims in \eqref{eq:bsc_means} are established, the remaining claim \eqref{eq:bsc_strict} follows directly by combining them with \eqref{eq:delay_sup}--\eqref{eq:velocity_formula}.  We first prove the expression for $\e[T_1]$, and then outline the strict inequality for $\e[T_2]$, deferring the full details to Appendix \ref{app:T2_BSC}.
	
{\bf The expression for $\e[T_1]$.}
With $m=1$, the problem reduces to point-to-point transmission of a single bit over a BSC, for which repetition followed by majority decoding is known to be optimal (see, e.g., \cite[Thm.~36]{ChenLinMoser13}). With this optimal strategy in mind, we determine $\p(T_1=n)=F_1(n)-F_1(n-1)$ by examining the effect of one additional received symbol on the optimal error probability in two separate cases:
\begin{itemize}
	\item Upon increasing the number of received symbols from $2\ell-1$ to $2\ell$ (for $\ell\geq 1$), we claim that ignoring the last received symbol remains an optimal decoding rule. This is because the additional symbol can turn a strict majority into a tie but cannot reverse the majority, and in the case of a tie either decoding decision is optimal. It follows that $e_1(2\ell)=e_1(2\ell-1)$.
	\item Upon increasing the number of received symbols from $2\ell$ to $2\ell+1$ (for $\ell\geq 0$), the only improvement occurs in the case of a tie among the first $2\ell$ received symbols. On this event, the two hypotheses are equiprobable, and the additional symbol reduces the conditional error probability from $\frac12$ to $p$. Since the tie has probability $\binom{2\ell}{\ell}[p(1-p)]^\ell$ under either hypothesis, we obtain $e_1(2\ell)-e_1(2\ell+1)=(\frac12-p)\binom{2\ell}{\ell}[p(1-p)]^\ell$.
\end{itemize}
Recalling that $F_1(0)=0$, $F_1(n)=1-2e_1(n)$, and writing $\delta=1-2p$, it follows that
\begin{equation}
	\p(T_1=2\ell+1)=F_1(2\ell+1)-F_1(2\ell)=\delta\binom{2\ell}{\ell}[p(1-p)]^\ell,\qquad \ell\geq 0, \label{eq:bsc_pmf}
\end{equation}
with all even values of $T_1$ having probability zero.

Using \eqref{eq:bsc_pmf}, the identity $p(1-p)=\frac14(1-\delta^2)$, and the binomial series formula $\sum_{\ell=0}^{\infty}\binom{2\ell}{\ell}x^\ell=(1-4x)^{-1/2}$ for $|x|<\frac14$, the probability generating function of $T_1$ with argument $z\in[0,1]$ is given by
\begin{align}
	\e[z^{T_1}]&=\delta z\sum_{\ell=0}^{\infty}\binom{2\ell}{\ell}\big[p(1-p)z^2\big]^\ell\\
	&=\frac{\delta z}{\sqrt{1-(1-\delta^2)z^2}}. \label{eq:bsc_pgf}
\end{align}
Differentiating at $z=1$ then gives $\e[T_1]=\delta^{-2}$, as claimed.\footnote{The point $z=1$ lies in the interior of the interval of convergence since $\delta>0$.}

{\bf The strict inequality for $\e[T_2]$ (outline).}  By Lemma~\ref{lem:convolution}, we have $\p(T_2>n)\geq\p(T_1+\widetilde T_1>n)$ for every $n$, and by the tail-sum formula for the expectation (see \eqref{eq:mean_testing_time}), it suffices to establish strict inequality for a single value of $n$. We show in Appendix~\ref{app:T2_BSC} that this holds for $n=4$.  The key observation is that equality in the coupling argument of Lemma~\ref{lem:convolution} would require the same decoder to be optimal for several different pairs of input sequences on the second link. In particular, when the coupled observations at the relay first disagree at time $3$, optimality requires the decoder to base its decision solely on the fourth received symbol. However, such a decoder cannot attain the required performance when the first disagreement occurs at time $1$.
\end{proof}

Finding the exact information velocity for the BSC remains open for all $p\in(0,\frac12)$, with substantial gaps between the known achievability and converse bounds. In particular, the achievability results of \cite{schulman_1994,Lin22Velocity} were primarily aimed at establishing scaling laws, with little attention paid to optimizing the associated constants.

\subsection{The $r=1$ Converse for General DMCs} \label{sec:single_hop}

In the preceding two subsections on the BEC and BSC, we evaluated the following upper bound on $v(W)$ corresponding to $r=1$ in \eqref{eq:delay_sup}:
\begin{equation}
    v(W)\leq\frac{1}{\e[T_1]}=\frac{1}{2\sum_{t=0}^\infty e_1(t)}. \label{eq:single_hop_converse}
\end{equation}
For general DMCs, this bound is more complicated, since it involves the optimal single-bit error probabilities for all transmission times.  The following lemma gives simple single-letter upper and lower bounds on $1/\e[T_1]$, and shows that the BSC and BEC represent opposite extremes among all channels with a given Dobrushin coefficient (e.g., see \cite[Thm.~33.4]{PolyanskiyWu}), defined as
\begin{equation}
    \eta_{\rm TV}(W):=\max_{x,x'\in\mathcal{X}}\TV(W_x,W_{x'})=F_1(1), \label{eq:dobrushin}
\end{equation}
where $W_x=W(\cdot|x)$.

\begin{lemma} \label{lem:dobrushin}
    For any DMC $W$ with positive channel capacity, we have
    \begin{equation}
        \eta_{\rm TV}(W)^2\leq\frac{1}{\e[T_1]}\leq\eta_{\rm TV}(W). \label{eq:dobrushin_bounds}
    \end{equation}
    Moreover, among all channels with a given Dobrushin coefficient $\delta\in(0,1)$, the lower and upper bounds are attained by the ${\rm BSC}\big(\frac{1-\delta}{2}\big)$ and ${\rm BEC}(1-\delta)$, respectively.
\end{lemma}

\begin{proof}
     Set $\delta=\eta_{\rm TV}(W)$.  If $\delta=1$, then $F_1(1)=1$ by \eqref{eq:dobrushin}, so $T_1=1$ almost surely and both inequalities in \eqref{eq:dobrushin_bounds} hold with equality. In the following, we assume that $0<\delta<1$.
     
     We first establish the lower bound in \eqref{eq:dobrushin_bounds}. Choose two inputs $x_0,x_1$ attaining the maximum in \eqref{eq:dobrushin}, and consider sending $x_\theta$ in a single channel use (for $\theta\in\{0,1\}$) and performing an optimal binary hypothesis test at the output. The resulting binary channel has average error probability $p=e_1(1)=\frac12(1-\delta)$ by \eqref{eq:testing_advantage} and \eqref{eq:dobrushin}.  By the randomized symmetrization argument in the proof of Lemma~\ref{lem:concentration}, we can therefore simulate a BSC$(p)$ using a single use of $W$. 
    Applying this construction independently $t$ times, and recalling that allowing randomized protocols does not decrease the optimal average error probability, it follows that
    \begin{equation}
        e_1(t;W)\leq e_1(t;\mathrm{BSC}(p)),
    \end{equation}
    where we have made the dependence of $e_1(t)$ on the channel explicit. Summing over $t$ and using \eqref{eq:mean_testing_time} and \eqref{eq:bsc_means}, we obtain
    \begin{equation}
        \e[T_1]\leq\frac{1}{(1-2p)^2}=\frac{1}{\delta^2}
    \end{equation}
    as claimed.
    
    For the upper bound in \eqref{eq:dobrushin_bounds}, letting $x^t,\bar{x}^t\in\mathcal{X}^t$ represent the two length-$t$ input sequences corresponding to $\Theta=0$ and $\Theta=1$, we have
    \begin{align}
        2e_1(t)&=\min_{x^t,\bar{x}^t\in\mathcal{X}^t}\sum_{y^t\in\mathcal{Y}^t}\min\left\{\prod_{i=1}^t W(y_i|x_i),\prod_{i=1}^t W(y_i|\bar{x}_i)\right\} \label{eq:dobrushin_testing}\\
        &\geq\min_{x^t,\bar{x}^t\in\mathcal{X}^t}\sum_{y^t\in\mathcal{Y}^t}\prod_{i=1}^t\min\{W(y_i|x_i),W(y_i|\bar{x}_i)\} \label{eq:dobrushin_min}\\
        &=\min_{x^t,\bar{x}^t\in\mathcal{X}^t}\prod_{i=1}^t\big(1-\TV(W_{x_i},W_{\bar{x}_i})\big) \label{eq:dobrushin_tv}\\
        &=(1-\delta)^t, \label{eq:dobrushin_product}
    \end{align}
    where \eqref{eq:dobrushin_testing} follows from \eqref{eq:TV}--\eqref{eq:testing_advantage} along with the memoryless property of $W$, \eqref{eq:dobrushin_min} follows from the fact that $\min\{\prod_i a_i,\prod_i b_i\}\geq\prod_i\min\{a_i,b_i\}$ for nonnegative $(a_i,b_i)_{i=1}^t$, \eqref{eq:dobrushin_tv} follows by factorizing the sum and again using \eqref{eq:TV}, and \eqref{eq:dobrushin_product} follows by choosing each pair $(x_i,\bar{x}_i)$ to attain the maximum in \eqref{eq:dobrushin}.
    Summing the resulting bound $2e_1(t)\geq(1-\delta)^t$ over $t$, we obtain
    \begin{equation}
        \e[T_1]=2\sum_{t=0}^\infty e_1(t)\geq\sum_{t=0}^\infty(1-\delta)^t=\frac{1}{\delta}
    \end{equation}
    as claimed.  
    The claimed equality cases then follow directly from the expressions for $\e[T_1]$ established in Sections~\ref{sec:bec} and \ref{sec:bsc}.
\end{proof}

We emphasize that it is the upper bound in \eqref{eq:dobrushin_bounds} that yields a converse for the information velocity, namely $v(W)\leq\eta_{\rm TV}(W)$.  The lower bound is included for comparison, and is of interest due to establishing the extremality of the BSC.

% Since $\eta_{\rm TV}(W)=1-2e_1(1)$, an equivalent interpretation of Lemma~\ref{lem:dobrushin} is that among all channels with a given optimal single-use error probability $e_1(1)$, the BSC maximizes $\sum_{t=0}^\infty e_1(t)$ and the BEC minimizes it.

\textbf{Comparison with the SDPI-based converse.} While the SDPI-based converse in \cite[Prop.~1]{Lin22Velocity} is stated for the BSC, its proof extends directly to general DMCs by replacing $(1-2p)^2$ therein by the general definition of the KL contraction coefficient \cite[Sec.~33.2]{PolyanskiyWu}:
\begin{equation}
    \eta_{\mathrm{KL}}(W):=\sup_{U\to X\to Y}\frac{I(U;Y)}{I(U;X)},
\end{equation}
where the supremum is over all Markov chains $U\to X\to Y$ with $P_{Y|X}=W$ and $I(U;X)>0$. This gives the following more general SDPI-based converse:
\begin{equation}
    v(W)\leq\eta_{\mathrm{KL}}(W). \label{eq:general_sdpi_converse}
\end{equation}
Notably, the bounds in \eqref{eq:dobrushin_bounds} are analogous to the following well-known bounds  \cite[Sec.~33.2]{PolyanskiyWu}:
\begin{equation}
    \eta_{\rm TV}(W)^2\leq\eta_{\mathrm{KL}}(W)\leq\eta_{\rm TV}(W), \label{eq:sdpi_dobrushin}
\end{equation}
with the same equality cases for the BSC and BEC. For both of these channels, the $r=1$ converse in \eqref{eq:single_hop_converse} is identical to the SDPI-based converse in \eqref{eq:general_sdpi_converse}, and it is therefore natural to ask whether the same is true for all DMCs.  
The following example shows that this is not the case, and that the SDPI-based converse can be strictly stronger.

\textbf{Example in which the SDPI converse is stronger.} We consider a channel $W$ with binary input $X$ and a pair of binary outputs $(Y,Z)$, whose conditional distribution given $X$ is described as follows:
\begin{itemize}
    \item $Z$ is equiprobable on $\{0,1\}$ and independent of $X$;
    \item $Y=X$ if $Z=0$, and $Y$ is the output of a BSC$(\frac14)$ with input $X$ if $Z=1$.
\end{itemize}
For any Markov chain $U\to X\to(Y,Z)$ with $P_{Y,Z|X}=W$, we have
\begin{align}
    I(U;Y,Z)&=I(U;Y|Z) \label{eq:I_step1} \\
    &=\frac12 I(U;X)+\frac12 I(U;Y|Z=1) \label{eq:I_step2} \\
    &\leq\frac12 I(U;X)+\frac12\Big(1-2\cdot\frac14\Big)^2 I(U;X) \label{eq:I_step3}\\
    &=\frac58 I(U;X),
\end{align}
where \eqref{eq:I_step1}--\eqref{eq:I_step3} all use the independence of $Z$ and $(U,X)$, \eqref{eq:I_step2} further uses the fact that $Y=X$ when $Z=0$, and \eqref{eq:I_step3} further applies the SDPI for the ${\rm BSC}(\frac14)$. It follows that $\eta_{\rm KL}(W)\leq\frac58$.

On the other hand, consider transmitting the same bit $t$ times over $W$. If at least one noiseless observation is obtained, the bit can be recovered perfectly. Otherwise, even using only the first observation gives an error probability of $\frac14$. It follows that $e_1(t)\leq 2^{-t}/4$ for $t\geq 1$, and hence
\begin{equation}
    \e[T_1]=1+2\sum_{t=1}^\infty e_1(t)\leq 1+\frac12\sum_{t=1}^\infty 2^{-t}=\frac32.
\end{equation}
Combining the preceding bounds gives $\eta_{\rm KL}(W)\leq\frac58<\frac23\leq\frac{1}{\e[T_1]}$.

\begin{remark}
    It remains an interesting open question as to whether the SDPI-based converse is always at least as strong as the $r=1$ converse, i.e., whether $\eta_{\rm KL}(W)\leq 1/\e[T_1]$ holds for every DMC $W$ of positive capacity.
\end{remark}

\subsection{An Alternative Characterization via Achievable Error Probabilities} \label{sec:finite_codes}

The characterization in \eqref{eq:delay_sup} expresses the optimal delay per hop $a(W)$ as a supremum over finite chain lengths, making it primarily suited to converse arguments via lower bounds. The following proposition shows that the achievability argument in Section~\ref{sec:amplification} gives a complementary characterization that permits upper bounds based on achievable finite-chain error probabilities.

\begin{proposition} \label{prop:finite_codes}
	Fix any DMC $W$ with positive channel capacity, and let $p_0$ and $A$ denote fixed constants for which the statement of Lemma~\ref{lem:seed} holds.\footnote{For the purposes of this proposition, the exponential error decay in Lemma~\ref{lem:seed} can be relaxed to a vanishing error probability as $d\to\infty$ with $k=1$.  For example, the main protocol from \cite{Lin22Velocity} suffices for this purpose, as we further discuss in Section~\ref{sec:computational}.} Then, the quantity $a(W)$ in \eqref{eq:delay_sup} can be written as
	\begin{equation}
		a(W)=\inf_{\substack{r,B,L\in\mathbb{Z}_{\geq 1}:\ B\geq r,\\ Le_r(B)<p_0}}\frac{B}{r}\left(1+\frac{A-1}{L}\right). \label{eq:delay_inf}
	\end{equation}
\end{proposition}
\begin{proof}
	For any feasible choice of $r,B,L$ in \eqref{eq:delay_inf}, combining Lemmas~\ref{lem:grouping} and~\ref{lem:seed} with $k=1$ gives a sequence of protocols with vanishing error probability and transmission times $n_m$ satisfying
	\begin{equation}
		\limsup_{m\to\infty}\frac{n_m}{m}\leq\frac{B}{r}\left(1+\frac{A-1}{L}\right).
	\end{equation} 
	By Theorem~\ref{thm:main}, this quantity must be at least $a(W)$. 
	
	Conversely, fix any $b>a(W)$ and choose $b'\in(a(W),b)$. For sufficiently large $L$, we have $b'\left(1+\frac{A-1}{L}\right)<b$.  
	Moreover, setting $B=\lfloor b'r\rfloor$, we have from \eqref{eq:vanishing_error} that $e_r(B)\to 0$ as $r\to\infty$, so for sufficiently large $r$ we have $Le_r(B)<p_0$. The resulting triplet $(r,B,L)$ is feasible in \eqref{eq:delay_inf} and satisfies
	\begin{equation}
		\frac{B}{r}\left(1+\frac{A-1}{L}\right)\leq b'\left(1+\frac{A-1}{L}\right)<b.
	\end{equation}
	Since this holds for every $b>a(W)$, the infimum in \eqref{eq:delay_inf} is at most $a(W)$.  Combining the inequalities in the two directions proves \eqref{eq:delay_inf}.
\end{proof}

The two characterizations in Theorem~\ref{thm:main} and Proposition~\ref{prop:finite_codes} serve complementary purposes in bounding the information velocity. Since \eqref{eq:delay_finite_sup} expresses $a(W)$ as a supremum, fixing $r$ and/or $N$ to any specific value yields an upper bound on $v(W)$, as we illustrated for the BSC in Section~\ref{sec:bsc}. Conversely, since \eqref{eq:delay_inf} expresses $a(W)$ as an infimum, any feasible choice of $(r,B,L)$ yields a lower bound on $v(W)$. Exact values of $e_r(\cdot)$ are not needed in either case: For the converse in \eqref{eq:delay_finite_sup}, we can substitute lower bounds on $e_r(t)$, and for the achievability bound in \eqref{eq:delay_inf}, we can use any upper bound on $e_r(B)$ (e.g., the error probability of a specific protocol) to verify feasibility.

A significant limitation of Proposition~\ref{prop:finite_codes} for obtaining quantitative achievability bounds is that the constant $A$ from Lemma~\ref{lem:seed} may be large, and similarly, $p_0$ may be small. For large $A$, making the multiplicative factor $1+(A-1)/L$ close to one requires a large value of $L$, which in turn makes the requirement $e_r(B) < p_0/L$ stringent, especially when $p_0$ is small.  Meeting this requirement (while keeping the delay per hop $B/r$ close to $a(W)$; see \eqref{eq:benefit_grouping}) may require large values of $r$ and $B$, for which finding a suitable finite-chain protocol may be computationally prohibitive. The extent to which this approach can be refined to yield competitive achievability bounds is left for future work.

The two characterizations also have an implication regarding the computability of $v(W)$.  To avoid complicated technical conditions, suppose that $W$ satisfies the mild condition of having rational entries.  Moreover, suppose that the constants $A$ and $p_0$ in Lemma~\ref{lem:seed} are given, with $p_0$ also being rational.  Then, for any fixed $r$ and $t$, the optimal error probability $e_r(t)$ can (in principle) be computed exactly by enumerating all deterministic protocols. As a result, by considering successively larger finite ranges of the parameters in \eqref{eq:delay_finite_sup} and \eqref{eq:delay_inf}, we obtain upper and lower bounds on $v(W)$ that converge to the same limit. In particular, given any desired accuracy $\epsilon>0$, we can terminate the search once the two bounds differ by at most $\epsilon$. While this establishes computability in principle, the procedure is extremely inefficient as described here, due to the exhaustive search over protocols.

\subsection{Continuity of Information Velocity} \label{sec:continuity}

The two characterizations of the information velocity in Theorem~\ref{thm:main} and Proposition~\ref{prop:finite_codes} allow us to establish the following continuity property.

\begin{lemma} \label{lem:continuity}
For any fixed finite input and output alphabets, the information velocity $v(W)$ is continuous in the entries of $W$, under the convention that $v(W)=0$ if $W$ has zero capacity.
\end{lemma}
\begin{proof}
For a fixed number of hops $r$ and duration $t$, the error probability of any given deterministic protocol is continuous in the channel transition probabilities. Since there are only finitely many such protocols, the minimum error probability $e_r(t)$ is also continuous in $W$. Hence, by \eqref{eq:delay_finite_sup}, $a(W)$ is the supremum of a family of continuous functions, and is therefore lower semicontinuous. 

Conversely, let $W$ have positive capacity and fix any $\eta>0$. By \eqref{eq:delay_inf}, we can choose $r,B,L$ such that $Le_r(B)<p_0$ and
\begin{equation}
    \frac{B}{r}\left(1+\frac{A-1}{L}\right)<a(W)+\eta. \label{eq:eta_deviation}
\end{equation}
By the continuity of $e_r(B)$, these parameters remain feasible in \eqref{eq:delay_inf} for all channels $W'$ sufficiently close to $W$. Hence, by \eqref{eq:delay_inf} and \eqref{eq:eta_deviation}, we have $a(W')<a(W)+\eta$ for all such $W'$. Since $\eta>0$ was arbitrary, this establishes the upper semicontinuity of $a(W)$. Combining this with lower semicontinuity, we conclude that $a(W)$, and hence $v(W)=1/a(W)$, is continuous at every positive-capacity channel.

Finally, suppose that $W$ has zero capacity, in which case all its rows are identical and $e_r(t)=\frac12$ for all $r,t$. Consider any positive-capacity channel $W'$ approaching $W$. For any fixed $N$, taking $r=1$ in \eqref{eq:delay_finite_sup} gives a lower bound on $a(W')$ that approaches $N$, by continuity of the error probabilities $e_1(t)$. Since $N$ is arbitrary, we obtain $a(W')\to\infty$ and hence $v(W')\to 0=v(W)$. This establishes that continuity also holds at zero-capacity channels.
\end{proof}

\section{Computational Considerations} \label{sec:computational}

While our focus is on the information-theoretic limits of the information velocity problem, here we briefly discuss the extent to which our results hold under computational constraints.  In particular, we argue that the information velocity remains unchanged when requiring the encoding and decoding complexity to be polynomial in the number of hops $m$, but we also highlight major limitations that make our underlying protocols highly impractical in their current form.

To see that polynomial complexity is attainable, recall that the proof of exponential achievability in Section~\ref{sec:amplification} combines the grouping strategy of Lemma~\ref{lem:grouping} with a BSC achievability result of Rajagopalan and Schulman \cite{schulman_1994} (Lemma~\ref{lem:seed}).  The latter result has the notable feature of attaining an exponentially small error probability, but the underlying protocol is computationally intractable as given.  On the other hand, if we forgo the requirement of exponential error decay and only require vanishing average error probability, we can instead use the computationally efficient protocol of \cite[Thm.~4]{Lin22Velocity}, which similarly permits the transmission of $k$ bits over $d$ sufficiently reliable BSCs in $N=\calO(d+k)$ time steps. 

With this modification, the same argument as that of Section~\ref{sec:amplification} and Appendix \ref{app:grouping} (without the expurgation or derandomization steps) gives a vanishing average error probability\footnote{Extending this argument to the maximal error criterion is less straightforward, since the expurgation step in Section~\ref{sec:amplification} involves a size-$2^k$ subset of an original set of $2^{k+1}$ messages, with no guarantee that the associated relabeling can be performed efficiently.} 
for any fixed $b>a(W)$ with $n=\lfloor bm\rfloor$ and $k\leq\rho m$ for sufficiently small $\rho>0$. Since the parameters $r,B,L$ are fixed independently of $m$, each invocation of the 1-bit protocol in Lemma~\ref{lem:grouping} incurs a computational cost that does not depend on $m$. Hence, we obtain a randomized protocol having polynomial encoding and decoding complexity with respect to $m$.\footnote{The same holds for a suitable deterministic protocol obtained by fixing the auxiliary randomness.  However, the averaging argument does not provide an efficient procedure for finding such a realization for each $m$. One could potentially avoid the need for auxiliary randomness altogether by adapting the analysis of \cite{Lin22Velocity} to asymmetric binary channels with sufficiently small conditional error probabilities, noting that each of the two conditional error probabilities of the 1-bit protocol is at most $2e_r(B)$.} 

Despite this positive result, it is important to highlight the following two major limitations:
\begin{itemize}
	\item \emph{Finding the finite-chain protocol.} Our proposed protocol uses an optimal $r$-hop 1-bit protocol of duration $B$ as a subroutine, i.e., one that attains $e_r(B)$.  We have not proposed any practical means for finding this optimal subroutine, and a direct exhaustive search would be over a number of protocols with \emph{doubly exponential} growth in $B$ (though still independent of $m$), due to being exponential in the number of received sequences.
	\item \emph{Implementing the finite-chain protocol.} Even given such an optimal $r$-hop $B$-step protocol, its encoding and decoding functions may require lookup tables of size exponential in $B$.
\end{itemize}
As discussed following Proposition~\ref{prop:finite_codes}, the requirement of a sufficiently small finite-chain error probability while keeping $B/r$ small may require large values of $B$, $L$, and $r$, particularly when the velocity $m/n$ is close to $v(W)$.   Hence, although the encoding and decoding complexity is polynomial in $m$, the dependence on the fixed parameters is likely to far outweigh the dependence on $m$ at practical problem sizes.  

Based on these limitations, we believe that our proposed protocol (in its current form) should be viewed as non-constructive and computationally inefficient for practical purposes.

\section{Conclusion}

In this paper, we established a multi-letter characterization of the information velocity for a tandem of identical discrete memoryless channels, and showed that the optimal error probability exhibits an exponential phase transition.  Furthermore, we showed that these results extend to the transmission of any number of bits growing sublinearly in the number of hops.  We explored several consequences of our characterization, including the continuity of the information velocity with respect to the channel transition probabilities, the non-tightness of the SDPI-based converse for the BSC, and connections with classical contraction coefficients for general DMCs.

Obtaining a more explicit (e.g., single-letter or numerically tractable) characterization of the information velocity remains challenging even for the BSC. While our results establish that the SDPI-based converse is not tight, they leave open the extent to which it can be improved. On the achievability side, we suspect that the bounds in \cite{schulman_1994,Lin22Velocity} can be substantially improved, but attaining the optimal velocity may potentially require fundamentally different protocols. It would also be of interest to explore further consequences of our characterization for both specific channels and general DMCs, as well as more refined questions such as the behavior of the optimal error probability near the critical velocity.

% Several questions remain open, including the exact characterization of the information velocity for specific channels such as the BSC, the behavior of the optimal error probability near the critical velocity, and the optimal trade-off between rate and velocity for linearly growing message lengths.  We also note that our results are primarily information-theoretic in nature. It would also be of interest to investigate the computational complexity of approaching the optimal information velocity, particularly under the exponential reliability and growing message length requirements considered in this paper.

\appendices

\section{Proof of Lemma \ref{lem:agreement} (Maximal Agreement Coupling)} \label{app:coupling}

% \cite{Vollering16,Ernst19MEXIT}
For any fixed string $u$ of length at most $n$, let $\mathcal{C}(u)$ denote the set of length-$n$ strings having prefix $u$. We write $P(\mathcal{C}(u))$ for the total measure of this set under $P$, and similarly for $Q(\mathcal{C}(u))$.  We proceed in several steps.

{\bf Iterative construction of the coupling.} 
We construct the desired joint distribution $\pi$ of $(A,B)$ iteratively, assigning probability mass to pairs of strings while prioritizing agreement on longer prefixes. Throughout the construction, we let $\widetilde P$ and $\widetilde Q$ denote the remaining portions of $P$ and $Q$ that have not yet been assigned to $\pi$. Accordingly, we initialize $\pi=0$, $\widetilde P=P$, and $\widetilde Q=Q$.  For simplicity of notation, the iteration indices for $\pi$, $\widetilde P$, and $\widetilde Q$ are left implicit.

We process the prefixes $u$ in decreasing order of length (with those of the same length ordered arbitrarily), from $n$ to $0$. For each prefix $u$, we define
\begin{equation}
	\alpha_u=\min\{\widetilde P(\mathcal{C}(u)),\widetilde Q(\mathcal{C}(u))\}. \label{eq:alpha_u}
\end{equation}
At a given iteration, we make no update if $\alpha_u = 0$, whereas if $\alpha_u>0$, then we add the following joint measure to $\pi$:
\begin{equation}
	\pi_u(a,b)=\alpha_u\frac{\widetilde P(a)\widetilde Q(b)}{\widetilde P(\mathcal{C}(u))\widetilde Q(\mathcal{C}(u))}, \quad a,b\in\mathcal{C}(u), \label{eq:pi_update}
\end{equation}
with zero measure outside $\mathcal C(u)\times\mathcal C(u)$.  Moreover, we subtract the two marginals of $\pi_u$ from $\widetilde P$ and $\widetilde Q$, respectively; this has the important consequence that the two marginals of $\pi$ are always $P-\widetilde P$ and $Q-\widetilde Q$, respectively (note that this trivially holds at initialization).  
Both marginals of $\pi_u$ have mass $\alpha_u$ and are proportional to the restrictions of $\widetilde P$ and $\widetilde Q$ to $\mathcal C(u)$, respectively, so by \eqref{eq:alpha_u}, their subtraction preserves the nonnegativity of $\widetilde P$ and $\widetilde Q$.

{\bf Analysis of a single iteration.} 
We claim that the following holds immediately after processing $u$:
\begin{equation}
	\pi(\mathcal{C}(u)\times\mathcal{C}(u)) = \min\{P(\mathcal{C}(u)),Q(\mathcal{C}(u))\}. \label{eq:pi_claim}
\end{equation}
To see this, we combine the following two observations:
\begin{itemize}
	\item By \eqref{eq:alpha_u} and \eqref{eq:pi_update}, processing $u$ removes mass $\alpha_u$ from both $\widetilde P(\mathcal{C}(u))$ and $\widetilde Q(\mathcal{C}(u))$, hence making at least one of them equal to zero.
	\item Since prefixes are processed in decreasing order of length, any pair $(a,b)$ assigned positive mass in $\pi$ so far (i.e., up to and including the processing of $u$) satisfies $a\in\mathcal{C}(u)$ if and only if $b\in\mathcal{C}(u)$. Hence, $\pi(\mathcal{C}(u)\times\mathcal{C}(u))$ equals both of the marginal masses $\pi(\mathcal{C}(u)\times\mathcal{Y}^n)$ and $\pi(\mathcal{Y}^n\times\mathcal{C}(u))$. Recalling that the marginals of $\pi$ are $P - \widetilde{P}$ and $Q - \widetilde{Q}$, these two expressions equal $P(\mathcal{C}(u))-\widetilde P(\mathcal{C}(u))$ and $Q(\mathcal{C}(u))-\widetilde Q(\mathcal{C}(u))$, respectively.
\end{itemize}
Rearranging terms in the second observation gives
\begin{align}
	P(\mathcal{C}(u))&=\pi(\mathcal{C}(u)\times\mathcal{C}(u))+\widetilde P(\mathcal{C}(u)), \label{eq:P_rearranged}\\
	Q(\mathcal{C}(u))&=\pi(\mathcal{C}(u)\times\mathcal{C}(u))+\widetilde Q(\mathcal{C}(u)), \label{eq:Q_rearranged}
\end{align}
and taking the minimum of these and applying the first observation yields \eqref{eq:pi_claim}.

Having established \eqref{eq:pi_claim} immediately after processing $u$, we next argue that the same equality remains true in all subsequent iterations. This is because at least one of the residual masses $\widetilde P(\mathcal{C}(u))$ and $\widetilde Q(\mathcal{C}(u))$ is zero, and the residual measures are non-increasing in subsequent iterations. Hence, no further mass can be assigned to $\mathcal{C}(u)\times\mathcal{C}(u)$.

{\bf Analysis of the final iteration.} 
At the final iteration, we process the empty prefix $u=\emptyset$, for which $\mathcal{C}(u)=\mathcal{Y}^n$. The two residual measures $\widetilde P$ and $\widetilde Q$ have equal total mass throughout the procedure, since they are initialized with unit mass and the same total mass $\alpha_u$ is subtracted from them at every iteration. Hence, processing the empty prefix leaves $\widetilde P=\widetilde Q=0$. Since the two marginals of $\pi$ are $P-\widetilde P$ and $Q-\widetilde Q$ throughout the procedure, they are exactly $P$ and $Q$ upon termination. Hence, the final joint distribution $\pi$ is a coupling of $P$ and $Q$.

Under this coupling, for every $0\leq t\leq n$, we have the following (with $|u|$ denoting the length of $u$):
\begin{align}
	\p(A_{1:t}=B_{1:t})
	&=\sum_{u:\,|u|=t}\pi(\mathcal{C}(u)\times\mathcal{C}(u))\\
	&=\sum_{u:\,|u|=t}\min\{P(\mathcal{C}(u)),Q(\mathcal{C}(u))\} \label{eq:AB_step2}\\
	&=1-\mathrm{TV}(P_{1:t},Q_{1:t}), \label{eq:AB_step3}
\end{align}
where \eqref{eq:AB_step2} follows from \eqref{eq:pi_claim}, and \eqref{eq:AB_step3} follows from the definition of total variation. This completes the proof.

\section{Proofs of Lemmas~\ref{lem:grouping} and~\ref{lem:seed} (Auxiliary Lemmas for Achievability with Exponential Error Decay)} \label{app:achievability}

\subsection{Proof of Lemma~\ref{lem:grouping} (Grouping Strategy and its Guarantees)} \label{app:grouping}

Let $d=\lceil m/(rL)\rceil$, and fix a protocol transmitting $k$ bits over a tandem of $d$ BSC$(p_0)$ links in $N$ time steps with average error probability at most $\epsilon$. We first consider the case that $m/(rL)$ is an integer and hence $m=rLd$, and address general $m$ towards the end of the proof.

\textbf{Division into groups and segments.} Since $m=rLd$, we can partition the $m$-hop chain as follows:
\begin{itemize}
	\item The $m$ hops are partitioned into $d$ \emph{groups} consisting of $rL$ consecutive hops each.
	\item Each group is further partitioned into $L$ \emph{segments} consisting of $r$ consecutive hops each.
\end{itemize}
As outlined following the statement of Lemma~\ref{lem:grouping}, we will use a 1-bit $r$-hop protocol on each segment, along with direct forwarding between successive segments within each group, to emulate a BSC. We will then apply the given BSC protocol across the $d$ resulting BSCs.

\textbf{Construction of effective BSCs.} On each segment, we apply a 1-bit protocol of duration $B$ attaining average error probability $q=e_r(B)$ (i.e., an optimal protocol).  To handle the fact that the conditional error probabilities (given the two respective messages) may differ, we use a symmetrization argument, initially allowing the protocol to be randomized but then removing the need for such randomness towards the end of the proof.
 
 Specifically, as in the proof of Lemma~\ref{lem:concentration}, we add the same uniform random bit (mod 2) to the input and the decoded output of each segment, so that the conditional error probability is $q$ for either input bit. This yields an effective BSC$(q)$. We use a fresh independent bit for each invocation, shared by the two endpoints of the segment. Apart from its input bit, each invocation uses only this shared bit and the channel outputs on the segment during the allotted $B$ time steps.

Within each group, we forward the decoded bit from one segment to the next, which induces a cascade of $L$ independent BSC$(q)$ links. The resulting end-to-end crossover probability is $\bar q=\p(Z\text{ is odd})$, where $Z\sim\mathrm{Bin}(L,q)$ counts the number of bit flips. By the union bound and the assumption $Le_r(B)\leq p_0$ in the lemma statement, we have
\begin{equation}
	\bar q\leq\p(Z\geq 1)\leq Lq\leq p_0. \label{eq:group_crossover}
\end{equation}
To induce the exact crossover probability $p_0$, we independently flip the output of each such cascade with probability $\alpha=(p_0-\bar q)/(1-2\bar q)$, so that $\bar q(1-\alpha)+(1-\bar q)\alpha=p_0$.

\textbf{Transmission schedule.} We refer to the time steps of the given BSC protocol as \emph{logical time steps}, and those of the original $m$-hop chain as \emph{physical time steps}. We partition the physical time steps into \emph{blocks} of size $B$, with block $t$ consisting of steps $(t-1)B+1,\ldots,tB$.  Each logical transmission across a group takes $L$ blocks (i.e., $LB$ physical time steps), but the overlap between successive transmissions will allow us to initiate a new logical transmission in every block, as detailed below.

A bit entering a group in block $t$ traverses its $L$ segments in blocks $t,\ldots,t+L-1$. Since the segments can operate concurrently, a new bit can enter the group in block $t+1$ while the preceding bit traverses the second segment, the bit before that traverses the third segment, and so on.  At the first node of each group, we apply the encoding functions of the given BSC protocol. Specifically, at logical time step $s$, the group inputs are determined as follows:
\begin{itemize}
	\item Node $0$ determines the input to group $1$ from $\Theta$.
	\item For $j=1,\ldots,d-1$, node $jrL$ (i.e., the node connecting groups $j$ and $j+1$) determines the input to group $j+1$ from the first $s-1$ output bits of group $j$.
\end{itemize}
We are required to schedule the transmissions so that these output bits are available when needed.

\begin{figure}[t]
\centering
\begin{tikzpicture}[x=.90cm,y=-.58cm,font=\small]
\definecolor{stepred}{RGB}{178,47,53}
\definecolor{stepgreen}{RGB}{0,118,69}
\definecolor{stepblue}{RGB}{28,87,174}
\definecolor{stepgray}{RGB}{237,241,245}
\definecolor{edgegray}{RGB}{144,155,166}
\node at (4,-1.55) {Block $t$};
\node at (-.82,-.57) {Segment $\ell$};
\foreach \t in {1,...,8}{
  \node at (\t-.5,-.57) {$\t$};
  \draw[edgegray!60,thin] (\t,-.08) -- (\t,7.06);
}
\draw[edgegray!60,thin] (0,-.08) -- (0,7.06);
\foreach \j in {1,2}{
  \pgfmathsetmacro{\toprow}{3.98*(\j-1)}
  \node[anchor=east] at (-1.55,\toprow+1.5) {Group $\j$};
  \draw[black!60] (-1.22,\toprow+.05) -- (-1.34,\toprow+.05)
      -- (-1.34,\toprow+2.95) -- (-1.22,\toprow+2.95);
  \foreach \ellidx in {1,2,3}{
    \pgfmathsetmacro{\row}{\toprow+\ellidx-1}
    \node at (-.79,\row+.5) {$\ellidx$};
    \foreach \s in {1,...,4}{
      \pgfmathtruncatemacro{\col}{\s-1+2*(\j-1)+\ellidx-1}
      \def\bg{stepgray}\def\fg{black}
      \pgfmathtruncatemacro{\pairindex}{\s-\j+1}
      \ifcase\pairindex\relax
      \or \def\bg{stepred!19}\def\fg{stepred!80!black}
      \or \def\bg{stepgreen!20}\def\fg{stepgreen!80!black}
      \or \def\bg{stepblue!19}\def\fg{stepblue!80!black}
      \fi
      \path[fill=\bg,draw=edgegray,thin] (\col,\row) rectangle ++(1,1);
      \node[text=\fg] at (\col+.5,\row+.5) {$\s$};
    }
  }
}
% Each arrow points from output s of group 1 to input s+1 of group 2.
\foreach \x/\shadecolor in {2.5/stepred,3.5/stepgreen,4.5/stepblue}{
  \draw[->,>=stealth,very thick,\shadecolor] (\x,2.91) -- ++(1,1.16);
}
\end{tikzpicture}
\caption{Transmission schedule for $d=2$, $L=3$ and $N=4$. Each column represents a block of $B$ physical time steps, and each label in $\{1,2,3,4\}$ indicates the logical time step being simulated. For $s=1,2,3$, the arrow from step $s$ to step $s+1$ shows that the output of group~1 at step $s$ is available just in time to determine the input to group~2 at step $s+1$.}
\label{fig:pipeline}
\end{figure}
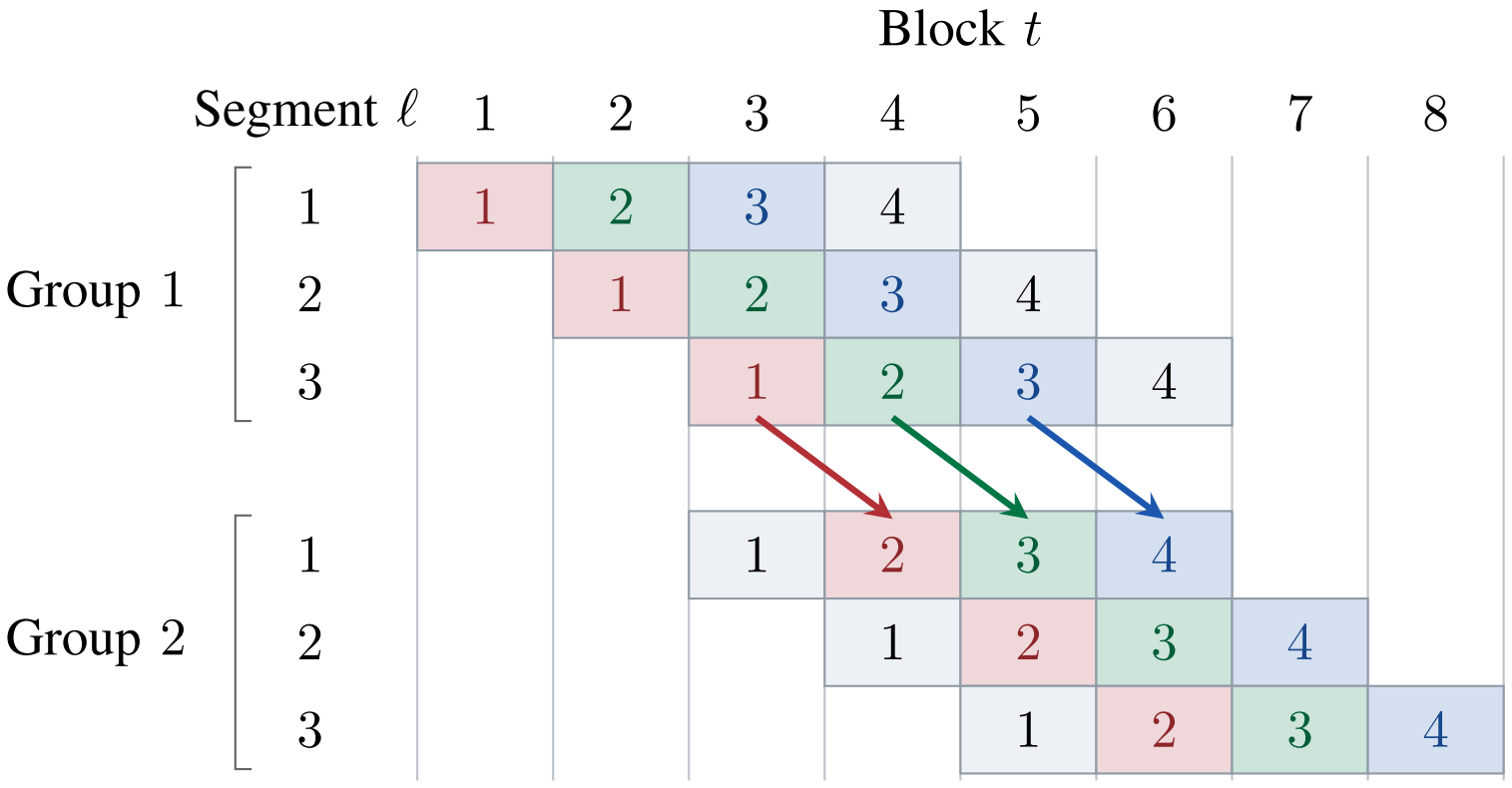

We claim that it suffices to start each group $L-1$ blocks after the start of the preceding group (see Figure \ref{fig:pipeline} for an illustration).  
Specifically, we let the input bit for logical time step $s$ enter group $j$ in block $t_j(s)$, where
\begin{equation}
	t_j(s)=s+(j-1)(L-1), \qquad 1\leq s\leq N,\quad 1\leq j\leq d. \label{eq:pipeline}
\end{equation}
To establish that this is sufficient, observe that for $s\geq 2$, group $j$ completes its transmission for logical time step $s-1$ at the end of block
\begin{equation}
	t_j(s-1)+L-1=t_{j+1}(s)-1.
\end{equation}
Hence, all the required outputs are available by the beginning of block $t_{j+1}(s)$, as desired. For $s=1$, no previous outputs are needed.

Under this schedule, the final group ($d$) completes the final step ($N$) in block $t_d(N)+L-1$, giving a total transmission time of
\begin{equation}
	n=B\big(t_d(N)+L-1\big)=B\big(N+d(L-1)\big). \label{eq:grouping_time_avg}
\end{equation}

\textbf{Equivalence to the BSC protocol.} By \eqref{eq:pipeline}, the transmission corresponding to logical time step $s$ traverses segment $\ell$ of group $j$ in block $t_j(s)+\ell-1$. Hence, different logical time steps use disjoint blocks on each segment (e.g., the blocks labeled $1,2,3,4$ in any given row of Figure~\ref{fig:pipeline}), and different groups use disjoint sets of links. It follows that the channel noise and auxiliary randomness used for each transmission through a group are independent of those used for all other transmissions, as well as of the message and the outputs of all groups at preceding logical time steps. Together with the crossover probability calculation above, this establishes that the $d$ groups act as independent memoryless BSC$(p_0)$ links. Since we use the same encoding and decoding functions as in the given BSC protocol, the resulting average error probability is at most $\epsilon$.

\textbf{General chain lengths and removing protocol randomness.} Recall that for general values of $m$ we choose $d=\lceil m/(rL)\rceil$. In this case, we can still consider the above construction over $rLd \ge m$ hops.  Given the history $H_m(n)$ at node $m$, the decoder at node $m$ can simulate the remaining $rLd-m$ hops locally using the prescribed encoding functions, the auxiliary random bits, and independent channel noise for the simulated links. This preserves the error probability and requires no additional channel uses.

The resulting randomized protocol thus has average error probability at most $\epsilon$. As noted in Section~\ref{sec:setup}, there exists a fixed choice of all auxiliary randomness\footnote{This includes the shared uniform bits used for symmetrization, the independent bit flips used to increase the crossover probability from $\bar q$ to $p_0$, and the artificial channel noise used to simulate the final $rLd-m$ hops.} for which the average error probability is no greater than that of the randomized protocol.

\subsection{Proof of Lemma~\ref{lem:seed} (Exponential Reliability over a Tandem of BSCs)} \label{app:seed}

We first consider a tandem of $d$ \emph{noiseless} binary channels. By transmitting the $k$ message bits in succession and having each relay forward each received bit at the next time step, we can transmit the entire message in $T=d+k-1$ time steps.

We now apply the coding theorem for distributed computation of Rajagopalan and Schulman \cite[Thm.~1.1]{schulman_1994}. For a bounded-degree network of $N'$ nodes, this result allows a noiseless protocol of duration $T$ to be simulated over BSCs of fixed positive capacity in $\calO(T+\log N')$ time steps, with probability of failure at most $e^{-\Omega(T)}$. Note that the network model in \cite[Sec.~2]{schulman_1994} permits directed links without requiring communication in the reverse direction, thus aligning with our feedback-free problem setting.

Fix any $p_0\in(0,\frac12)$. Applying this general result to the above direct forwarding protocol with $N'=d+1$ and $T=d+k-1$, we obtain a protocol over a tandem of BSC$(p_0)$ links with transmission time $\calO(T+\log N')=\calO(d+k)$ and average error probability at most $e^{-\Omega(d+k)}$. For sufficiently large $d+k$, these expressions are upper bounded by $A(d+k)$ and $e^{-\gamma(d+k)}$ for suitable constants $A$ and $\gamma$, as desired.  The finitely many remaining pairs $(d,k)$ can be accommodated by decreasing $\gamma$ if necessary, since even a constant decoder has average error probability $1-2^{-k}<1$.

\section{Proof of $\e[T_2] > 2 \e[T_1]$ in Proposition \ref{prop:bsc} (BSC Converse)} \label{app:T2_BSC} 

Note that with $m=2$, we have that node $0$ is the source, node $1$ is the relay, and node $2$ is the destination.   We proceed in several steps.

{\bf A sufficient condition for strict inequality.} 
Towards establishing the strict inequality in \eqref{eq:bsc_means}, observe that
Lemma~\ref{lem:convolution} gives the following for all $n \ge 0$:
\begin{equation}
	\p(T_2>n)\geq\p(T_1+\widetilde T_1>n), \label{eq:T2_ineq}
\end{equation}
where $\widetilde T_1$ is an independent copy of $T_1$.  
By the tail-sum formula for the mean (as we used in \eqref{eq:mean_testing_time}), in order to establish $\e[T_2]>2\e[T_1]$, it suffices to show that \eqref{eq:T2_ineq} is strict for at least one value of $n$. We will show that this is the case for $n=4$.

{\bf Setting up a proof by contradiction.}  
Assume for contradiction that equality holds in \eqref{eq:T2_ineq} for $n=4$. Equivalently, taking complements and recalling \eqref{eq:define_T}, this assumption can be written as
\begin{equation}
	F_2(4)=\p(T_1+\widetilde T_1\leq 4). \label{eq:F_assump}
\end{equation}
We consider a deterministic protocol attaining the optimal error probability $e_2(4)=\frac12(1-F_2(4))$, and revisit the proof of Lemma~\ref{lem:convolution} with $r=s=1$ and $n=4$ to determine when equality can hold at each step.

{\bf Coupling argument and an upper bound on $F_2(4)$.} 
As in the proof of Lemma~\ref{lem:convolution}, we couple the two received sequences at the relay (i.e., $H_1(4)$ in the notation of \eqref{eq:history}) under $\Theta=0$ and $\Theta=1$. Denote these sequences by $A$ and $B$ respectively, and let $\tau$ denote the first disagreement time (or $\tau = \infty$ if $A=B$). We also recall the analysis of successive transmission times leading to \eqref{eq:bsc_pmf}, which gives
\begin{equation}
	F_1(0) = 0, \quad F_1(1)=F_1(2)=\delta, \quad F_1(3)>\delta \label{eq:F4_vals}
\end{equation}
with $\delta=1-2p$.  We can then upper bound $F_2(4)$ as follows:
\begin{align}
	F_2(4)&\leq\e[F_1(4-\tau)] \label{eq:four_tick_cond}\\
	&=\big(F_1(3)-\delta\big)\p(\tau=1)+\delta\p(\tau\leq 3) \label{eq:four_tick_expand}\\
	&\leq\big(F_1(3)-\delta\big)\delta+\delta F_1(3) \label{eq:four_tick_bound}\\
	&=\p(T_1+\widetilde T_1\leq 4), \label{eq:four_tick_conv}
\end{align}
where \eqref{eq:four_tick_cond} follows from the optimality of the protocol and \eqref{eq:tv_cond_bound} (along with the definition of $F_m(n)$ in \eqref{eq:testing_advantage}), \eqref{eq:four_tick_expand} follows from \eqref{eq:F4_vals} and the convention that $F_1(4-\tau)=0$ for $\tau=\infty$, \eqref{eq:four_tick_bound} follows from \eqref{eq:J_cdf} with $t=1$ and $t=3$, and \eqref{eq:four_tick_conv} follows from \eqref{eq:F4_vals} and the convolution identity in \eqref{eq:conv_sum} with $r=s=1$ and $n=4$.

{\bf The conditions for equality.} By the assumption in \eqref{eq:F_assump}, equality must hold in both \eqref{eq:four_tick_cond} and \eqref{eq:four_tick_bound}. We first consider \eqref{eq:four_tick_bound}. Since $F_1(3)-\delta>0$ (due to \eqref{eq:F4_vals}) and $\delta>0$, equality requires $\p(\tau=1)=\delta$ and $\p(\tau\leq 3)=F_1(3)$. Moreover, $\p(\tau\leq 2)\leq F_1(2)=\delta$ by \eqref{eq:J_cdf}, so we also have $\p(\tau\leq 2)=\delta$. Combining these findings gives
\begin{equation}
	\p(\tau=1)=\delta>0,\qquad \p(\tau=3)=F_1(3)-\delta>0.
\end{equation}

Next, we consider the conditions for equality in \eqref{eq:four_tick_cond}. Let $\mathcal{D}_1 \subseteq \{0,1\}^4$ be the set of received sequences at node $2$ for which the decoder declares $\hat{\Theta}=1$. As in the proof of Lemma~\ref{lem:convolution}, let $Q_u$ denote the distribution of the received sequence at node $2$ when the relay observes $u \in \{0,1\}^4$ and transmits $(x_{i,1}(u))_{i=1}^4$.\footnote{Note that by strict causality, $x_{i,1}(u)$ depends on $u$ only through $u_{1:i-1}$.} For any realization $(a,b)$ of the coupled relay sequences $(A,B)$ having first disagreement index $\tau=t < \infty$, we have
\begin{equation}
	Q_b(\mathcal{D}_1)-Q_a(\mathcal{D}_1)\leq\TV(Q_a,Q_b)\leq F_1(4-t), \label{eq:Q_diff}
\end{equation}
where the first step follows from the definition of total variation distance, and the second step follows from \eqref{eq:tv_fixed_pair}. The same conclusion holds when $t=\infty$, in which case $a=b$ and $Q_a=Q_b$, so both sides of \eqref{eq:Q_diff} are zero.

Averaging the left-hand side of \eqref{eq:Q_diff} over the coupled pair $(A,B)$ gives
\begin{align}
	\e[Q_B(\mathcal{D}_1)-Q_A(\mathcal{D}_1)]
	&=\p(\hat{\Theta}=1\mid\Theta=1)-\p(\hat{\Theta}=1\mid\Theta=0) \label{eq:Qdiff_step1}\\
	&=1-2\p(\hat{\Theta}=0,\Theta=1)-2\p(\hat{\Theta}=1,\Theta=0) \label{eq:Qdiff_step1a}\\
	&=1-2e_2(4) \label{eq:Qdiff_step2}\\
	&=F_2(4), \label{eq:Qdiff_step3}
\end{align}
where \eqref{eq:Qdiff_step1} follows from the definition of $Q_u$ and the prescribed marginals of $(A,B)$, \eqref{eq:Qdiff_step1a} uses the fact that the two messages are equiprobable, \eqref{eq:Qdiff_step2} uses the optimality of the protocol, and \eqref{eq:Qdiff_step3} follows from \eqref{eq:testing_advantage}.
By \eqref{eq:four_tick_cond} holding with equality, we also have $\e[F_1(4-\tau)]=F_2(4)$. Since $Q_B(\mathcal{D}_1)-Q_A(\mathcal{D}_1)\leq F_1(4-\tau)$ holds pointwise by \eqref{eq:Q_diff} and the two sides have the same expectation, equality must hold almost surely. That is, for every pair $(a,b)$ having positive probability and first disagreement time $t$, we have
\begin{equation}
	Q_b(\mathcal{D}_1)-Q_a(\mathcal{D}_1)=F_1(4-t). \label{eq:conditional_equality}
\end{equation}
In particular, both inequalities in \eqref{eq:Q_diff} must hold with equality, so for each such pair $(a,b)$ we must have
\begin{equation}
	Q_b(\mathcal{D}_1)-Q_a(\mathcal{D}_1)
	=\max_{\mathcal{D}\subseteq\{0,1\}^4}\big(Q_b(\mathcal{D})-Q_a(\mathcal{D})\big). \label{eq:optimal_region}
\end{equation}

{\bf Establishing that \eqref{eq:conditional_equality} gives a contradiction.}  
Fix a pair $(a,b)$ satisfying \eqref{eq:conditional_equality} with $t=3$. Then the two input sequences on the relay-to-decoder link agree up to time $3$.  On the other hand, \eqref{eq:F4_vals} gives $F_1(1)=\delta > 0$, and for this to be consistent with \eqref{eq:conditional_equality}, we must have $x_{4,1}(a)\ne x_{4,1}(b)$. Every length-3 prefix $y_{1:3}$ at the decoder has the same positive probability under $Q_a$ and $Q_b$, and comparing the probabilities of the fourth output and using $0<p<\frac12$, we obtain for every $y_{1:4}\in\{0,1\}^4$ that
\begin{equation}
	Q_b(y_{1:4})>Q_a(y_{1:4})\quad\Longleftrightarrow\quad y_4=x_{4,1}(b),
\end{equation}
with the reverse strict inequality when $y_4\ne x_{4,1}(b)$.  It follows that including any sequence with $y_4=x_{4,1}(b)$ in $\mathcal{D}_1$ strictly increases $Q_b(\mathcal{D}_1)-Q_a(\mathcal{D}_1)$, whereas including any other sequence strictly decreases it, so we deduce from \eqref{eq:optimal_region} that
\begin{equation}
	\mathcal{D}_1=\{y_{1:4}\in\{0,1\}^4:y_4=x_{4,1}(b)\}. \label{eq:dec4}
\end{equation}
We now show that this decoding region is incompatible with \eqref{eq:conditional_equality} for $t=1$.  Fix any realization $(a',b')$ of $(A,B)$ with $\tau=1$ (i.e., differing in the first symbol). Since the decoding region in \eqref{eq:dec4} depends only on the fourth received symbol and the channel is a BSC, we have $Q_{a'}(\mathcal{D}_1),Q_{b'}(\mathcal{D}_1)\in\{p,1-p\}$, and hence
\begin{equation}
	Q_{b'}(\mathcal{D}_1)-Q_{a'}(\mathcal{D}_1)\leq 1-2p=\delta<F_1(3),
\end{equation}
with the strict inequality using \eqref{eq:F4_vals}.  This finding contradicts \eqref{eq:conditional_equality} for this pair, thus completing the proof (by contradiction) that the inequality in \eqref{eq:T2_ineq} is strict for $n=4$. The tail-sum formula for the expectation then gives
\begin{equation}
	\e[T_2]=\sum_{n\geq 0}(1-F_2(n))>\sum_{n\geq 0}\p(T_1+\widetilde T_1>n)=2\e[T_1],
\end{equation}
as claimed.

\section*{AI Declaration}

This work was conducted with extensive assistance from AI tools (ChatGPT Astra, including Pro and Ultra settings). The main theoretical result in Theorem \ref{thm:main} was initially obtained by AI while exploring the topic.  Its implications and extensions were subsequently obtained through iterative interactions between the author and AI. The main proofs were initially drafted by AI, and were all carefully checked line-by-line by the author, followed by heavy editing or rewriting for incorporation into the paper.  The author takes full responsibility for the correctness and exposition of the results.

\bibliographystyle{IEEEtran}
\bibliography{general}
\end{document}